\documentclass[a4paper,11pt,fleqn]{article}
\usepackage[margin=18mm,top=23mm,bottom=23mm]{geometry}
\usepackage[T1]{fontenc}
\usepackage{amsmath,amssymb,amsfonts}
\usepackage{stix}
\usepackage{bm}
\usepackage{graphicx}
\usepackage{booktabs}
\usepackage{float}
\usepackage{algorithm}
\usepackage{algpseudocode}
\usepackage{tabularx}
\usepackage{array}
\usepackage[authoryear,longnamesfirst]{natbib}
\usepackage{microtype}
\usepackage{caption}
\usepackage[hidelinks]{hyperref}
\newcommand{\sep}{;\space}
\newcommand{\vect}[1]{\bm{#1}}

\title{Gradient alignment and response reconstruction for establishing group combinations in multivariable dimensionless correlations}
\author{Dingbang Yan\thanks{Corresponding author. \href{mailto:dingbang@chalmers.se}{dingbang@chalmers.se}. ORCID: \href{https://orcid.org/0009-0001-8845-0502}{0009-0001-8845-0502}.}
\and Hua-Dong Yao}
\date{}
\hypersetup{pdftitle={Gradient alignment and response reconstruction for establishing group combinations in multivariable dimensionless correlations},pdfauthor={Dingbang Yan and Hua-Dong Yao}}
\begin{document}
\maketitle
\begin{center}
\small Department of Mechanical Engineering, Chalmers University of Technology, Gothenburg, Sweden
\end{center}
\begin{abstract}
    Classical dimensional analysis provides a complete set of independent dimensionless groups, but fewer combinations may suffice to describe a physical response within a prescribed parameter domain. We formulate dimensionless-group reduction as an exponent-subspace identification problem under separate requirements on local scaling alignment and response accuracy. A direction tensor constructed from normalized response gradients in fixed logarithmic input coordinates yields, through its eigendecomposition, a nested sequence of exponent subspaces that are direction-optimal at their respective dimensions. For exact domain averages, this optimality allows insufficient group counts to be ruled out under a prescribed directional tolerance. Each subspace is assessed using two complementary criteria: the angular spread of local scaling directions relative to the subspace and the best attainable response reconstruction error using the retained coordinates. The effective group count is the smallest dimension along this sequence that satisfies both tolerances. The criteria are estimated using sampled response gradients and polynomial reconstruction. A mathematical example demonstrates that identical gradient-direction statistics can correspond to different minimum response errors. Applications to rough-pipe flow, turbulent tube heat transfer, and sphere drag illustrate the complementary roles of the two criteria. The identified groups recover known limiting physical dependencies, and their exponent combinations can change across parameter domains even when the effective group count remains unchanged. Independent quadrature calculations support the group-count decisions in the heat-transfer cases.
\end{abstract}

\noindent\textbf{Highlights}
\begin{itemize}
\setlength{\itemsep}{0pt}\setlength{\parskip}{0pt}\setlength{\parsep}{0pt}
\item Response accuracy and local scaling jointly guide dimensionless reduction.
\item A gradient-based method selects the number and form of combined groups.
\item The spectrum gives the best alignment over all exponent choices for each group count.
\item Dimensionless groups reflect physical dependence and can vary across input ranges.
\item The method is examined in three physical cases with distinct scaling behavior.
\end{itemize}

\noindent\textbf{Keywords:} Dimensional analysis \sep Dimensionless groups \sep Local scaling exponents \sep Subspace identification \sep Response reconstruction

\section{Introduction}
\label{sec:introduction}
Dimensional analysis is widely used in physics and engineering to simplify the representation of physical relationships and establish similarity relations and scaling laws~\citep{bridgman1922dimensional,langhaar1951dimensional,barenblatt1996scaling}. The Buckingham $\Pi$ theorem provides the mathematical foundation of classical dimensional analysis. For a physical response dependent on $m$ input quantities whose dimensional matrix has rank $r$, the theorem yields $d=m-r$ independent dimensionless input groups in terms of which the dimensionless response can be expressed~\citep{buckingham1914physically,curtis1982dimensional}. However, dimensional independence does not necessarily imply that every group is required to describe a particular physical response. Within a prescribed parameter domain, the dependence of the response may admit a representation involving fewer independent dimensionless groups. As physical conditions change, the relative importance of different dimensionless inputs may also change, leading to different scaling relationships across parameter domains.

Such a reduction may arise from the negligible influence of certain dimensionless groups or from underlying scaling relationships among them. In the latter case, even when all original groups influence the response, their effects may be represented through fewer independent combinations. The dimensionless groups obtained from classical dimensional analysis are not unique, since different bases of the null space of the dimensional matrix yield equivalent dimensionless representations~\citep{szirtes2007applied}. Within this mathematical structure, new dimensionless groups can be expressed as products of powers of the original groups. The problem is therefore to determine whether the original dimensionless representation can be reduced to fewer groups and, if so, to identify their number and corresponding exponent subspace based on the underlying scaling structure of the physical response.

The underlying scaling structure of a physical response can be examined through its local sensitivities to the dimensionless inputs. For a positive dimensionless response $y$ and positive dimensionless inputs $\Pi_i$, the logarithmic sensitivity $\partial\ln y/\partial\ln\Pi_i$ quantifies the local relative sensitivity of the response to the corresponding input, with the other inputs held fixed. If the response depends on a single combined group $Q=\prod_i\Pi_i^{a_i}$, its logarithmic sensitivity vector is proportional to the exponent vector. Although the magnitudes of the sensitivities may vary across the parameter domain, their ratios remain fixed wherever defined. More generally, if the response depends exactly on a reduced set of dimensionless groups, the directions of its nonzero logarithmic sensitivity vectors must lie in the subspace spanned by the corresponding exponent vectors~\citep{pinkus2015ridge}. The dimension and orientation of the subspace spanned by these sensitivity directions thus reflect the underlying scaling structure, with its dimension providing a lower bound on the number of groups required for an exact representation. For approximate reductions, two aspects must be considered: how closely the local scaling directions align with the retained exponent subspace and how accurately the response can be represented using only the retained groups. Since satisfying either requirement does not generally ensure satisfaction of the other, both must be assessed when identifying reduced dimensionless representations.

To address the limitations of classical dimensional analysis, various approaches have been developed to incorporate information about the physical response into the identification of dimensionless groups. Early work by \citet{mendez2005scaling} combined dimensional analysis with statistical regression to derive scaling laws and assess the relevance of dimensionless groups. From the perspective of dimension reduction, ridge approximation seeks low-dimensional linear combinations of the inputs that allow accurate representation of the response~\citep{constantine2017ridge,hokanson2018ridge}. Dimensionally constrained learning methods have also been developed to identify dimensionless groups and governing relationships from response data~\citep{bakarji2022buckingham,xie2022discovery}. To account for variations in scaling behavior across physical regimes, \citet{zhang2024clustering} incorporated clustering into data-driven dimensional analysis. More recently, information-theoretic approaches have been proposed to identify relevant dimensionless groups by evaluating the information they carry about the physical response~\citep{zhang2025mutual,yuan2025information}. These approaches differ not only in how dimensionless combinations are identified but also in the criteria used to assess the adequacy of the resulting representations.

Among gradient-based approaches, active-subspace methods are particularly relevant to the identification of dimensionless groups. \citet{constantine2017data} introduced active subspaces into dimensional analysis to construct and rank dimensionless combinations, with subsequent applications to heat transfer and other fluid-flow problems~\citep{jofre2020dimensional,xu2022ann,jofre2023dimensionality}. The leading active subspace minimizes the mean squared gradient component orthogonal to the retained subspace, which is equivalent to minimizing the squared directional departure weighted by the squared gradient magnitude. Under suitable assumptions, the discarded gradient energy provides an upper bound, up to a constant, on the mean squared error of the reduced response representation~\citep{constantine2014active,zahm2020gradient}. However, when the objective is to identify the underlying scaling structure of a physical response, the relative influences of different dimensionless inputs are of interest independently of the overall sensitivity magnitude. Even in regions where the response varies weakly, changes in sensitivity directions may reflect changes in the underlying physical dependencies. Normalized-gradient statistics have also been used for physical regime identification in conjunction with information-theoretic dimensionless learning~\citep{cheng2026aibuckingham}. The question addressed here is whether the original dimensionless representation admits further reduction under prescribed accuracy requirements on both local scaling alignment and response representation, and how the number and form of the retained groups can be determined accordingly.

To address this problem, we seek exponent subspaces that minimize the mean squared projection error of local sensitivity directions at each dimension. This formulation leads naturally to a direction tensor defined as the domain average of the outer products of normalized response gradients in fixed logarithmic input coordinates~\citep{fisher1987statistical}. Its eigendecomposition yields a sequence of nested exponent subspaces that minimize the directional departure at their respective dimensions~\citep{fan1949theorem}. When the direction tensor is evaluated exactly over the prescribed parameter domain, this optimality allows insufficient group counts to be ruled out under a given directional tolerance. The adequacy of each direction-optimal subspace is further assessed through the best attainable response reconstruction error using only the retained coordinates. The effective number of dimensionless groups is determined as the smallest dimension along this sequence that satisfies both the directional and response error tolerances, with the corresponding eigenvectors providing the group exponents. The numerical implementation estimates these criteria using sampled response gradients and polynomial response approximations, while bootstrap resampling is employed to assess subspace variability and identify potentially uncertain group-count decisions.

The proposed framework is examined using a constructed mathematical example and three established physical correlations. The mathematical example illustrates why directional statistics alone are insufficient to establish the accuracy of a reduced response representation. Rough-pipe flow is considered to examine whether the framework recovers the known scaling relationships in the laminar and fully rough limits and identifies the intermediate regime in which both Reynolds number and relative roughness are relevant. In turbulent tube heat transfer, the influence of the entrance correction on dimensionless-group reduction is investigated by varying tube length over matched Reynolds and Prandtl number ranges. This case examines whether the scaling criterion requires additional groups even when the response accuracy requirement is satisfied. Finally, sphere drag in continuum and rarefied flow is considered to investigate how the number and form of effective dimensionless groups vary with flow conditions and whether the identified groups capture the underlying physical dependencies.

\section{Methods}
\label{sec:method}

The objective is to identify reduced dimensionless representations that satisfy prescribed requirements on local scaling alignment and response accuracy within a given parameter domain. Retaining fewer dimensionless groups imposes two mathematical constraints: the local sensitivity directions that a reduced representation can accommodate and the response variations that it can distinguish. We use the first constraint to identify direction-optimal exponent subspaces and the second to assess the accuracy attainable using the corresponding dimensionless groups. Both criteria are first formulated at the domain level under a prescribed measure and subsequently estimated from sampled response values and gradients.

\subsection{Dimensionless groups as an exponent space}

Consider a physical response dependent on $m$ input quantities $\vect q=(q_1,\ldots,q_m)^{\mathsf T}$, which are assumed to be positive over the parameter domain of interest. We assume that the response can be expressed in dimensionless form using these input quantities. Let $\vect v_j$ denote the dimension vector of $q_j$, containing the exponents of its fundamental dimensions. For example, the dimension vector of velocity in mass, length and time coordinates is $(0,1,-1)^{\mathsf T}$. The dimensional matrix is defined as $\mathcal D=[\vect v_1,\ldots,\vect v_m]$, with $r=\operatorname{rank}(\mathcal D)$. According to the Buckingham $\Pi$ theorem~\citep{buckingham1914physically}, a set of $d=m-r$ independent dimensionless input groups can be constructed as
\begin{equation}
    \Pi_i=\prod_{j=1}^{m}q_j^{w_{ji}},\quad i=1,\ldots,d.
    \label{eq:var_undim}
\end{equation}
The cancellation of fundamental dimensions in each group requires its exponent vector $\vect w_i=(w_{1i},\ldots,w_{mi})^{\mathsf T}$ to satisfy
\begin{equation}
    \mathcal D\vect w_i=\vect 0,\quad i=1,\ldots,d.
\end{equation}
The linearly independent exponent vectors $\vect w_1,\ldots,\vect w_d$ therefore form a basis of the null space of $\mathcal D$.

The basis of the null space is not unique. Let $W=[\vect w_1,\ldots,\vect w_d]\in\mathbb R^{m\times d}$ denote the exponent matrix associated with the original dimensionless groups. Any other basis of the null space can be expressed as
\begin{equation}
    \hat W=WA,
\end{equation}
where $A\in\mathbb R^{d\times d}$ is an invertible matrix. The corresponding dimensionless groups are therefore given by
\begin{equation}
    \hat{\Pi}_j=\prod_{k=1}^{m}q_k^{\hat w_{kj}}=\prod_{i=1}^{d}\Pi_i^{A_{ij}},
    \quad j=1,\ldots,d.
    \label{eq:group_transformation}
\end{equation}
Thus, the product-of-powers form of the new dimensionless groups follows directly from the linear structure of the null space. Introducing logarithmic coordinates $x_i=\ln\Pi_i$ and $\hat x_j=\ln\hat{\Pi}_j$ transforms this multiplicative relationship into a linear transformation,
\begin{equation}
    \hat{\vect x}=A^{\mathsf T}\vect x,
    \label{eq:log_transformation}
\end{equation}
where $\vect x=(x_1,\ldots,x_d)^{\mathsf T}$ and $\hat{\vect x}=(\hat x_1,\ldots,\hat x_d)^{\mathsf T}$. Since $A$ is invertible, this transformation preserves all the information contained in the original dimensionless inputs without reducing their number.

In each analysis, we fix a reference set of physically interpretable dimensionless groups, such as the Reynolds and Prandtl numbers, and adopt the Euclidean metric in their logarithmic coordinate space. Although an invertible change of reference coordinates preserves the information contained in the dimensionless inputs, it does not generally preserve angles when the Euclidean metric is used in both coordinate systems. The subsequent directional analysis and the resulting reduction are therefore defined relative to the chosen reference groups and the prescribed parameter domain.

The physical response may depend on fewer combinations of the original dimensionless groups over a prescribed domain $\Omega$ in logarithmic input coordinates. Let $B=[\vect b_1,\ldots,\vect b_p]\in\mathbb R^{d\times p}$ be a matrix with $p<d$ linearly independent columns. Since $\mathcal DWB=0$, the columns of $WB$ define $p$ independent dimensionless groups,
\begin{equation}
    \hat{\Pi}_j=\prod_{i=1}^{d}\Pi_i^{B_{ij}},\quad j=1,\ldots,p.
\end{equation}
Introducing the logarithmic coordinates $z_j=\ln\hat{\Pi}_j$ gives
\begin{equation}
    \vect z=B^{\mathsf T}\vect x,
\end{equation}
where $\vect z=(z_1,\ldots,z_p)^{\mathsf T}$. Let $y(\vect x)=\Pi_o$ denote the dimensionless response. Further dimensionless-group reduction amounts to determining whether a matrix $B$ and a response function $g$ exist such that
\begin{equation}
    y(\vect x)\approx g(B^{\mathsf T}\vect x),\quad \vect x\in\Omega.
\end{equation}
The function $g$ is not restricted to a prescribed functional form but depends only on the retained logarithmic coordinates. Thus, dimensionless-group reduction within the classical dimensional analysis framework corresponds to linear dimensionality reduction in logarithmic input coordinates.

The exponent matrix $B$ is not unique for a given retained subspace. For any invertible matrix $R\in\mathbb R^{p\times p}$, the matrix $\widetilde B=BR$ spans the same column space as $B$, and the corresponding logarithmic coordinates satisfy
\begin{equation}
    \widetilde{\vect z}=R^{\mathsf T}\vect z.
\end{equation}
By defining $\widetilde g(\widetilde{\vect z})=g(R^{-\mathsf T}\widetilde{\vect z})$, we obtain
\begin{equation}
    \widetilde g(\widetilde B^{\mathsf T}\vect x)=g(B^{\mathsf T}\vect x).
\end{equation}
Thus, different bases of the same exponent subspace yield equivalent reduced dimensionless representations. The identification of effective dimensionless groups therefore amounts to identifying an exponent subspace $\mathcal S=\operatorname{col}(B)$, whose dimension determines the number of independent groups and whose basis vectors define their exponent combinations. Without loss of generality, the exponent subspace $\mathcal S$ can be represented by an orthonormal basis $V\in\mathbb R^{d\times p}$ satisfying $V^{\mathsf T}V=I_p$. Although this basis is not unique, the orthogonal projector $VV^{\mathsf T}$ onto $\mathcal S$ is uniquely determined by the subspace. A change of basis within this subspace is distinct from a change of the reference input coordinates, since the former preserves the retained subspace and the metric in the reference coordinate space.

\subsection{Local scaling directions and directional optimization}

To identify the underlying scaling structure of the physical response, we consider its local sensitivities to the reference dimensionless inputs. Assume that $y(\vect x)$ is differentiable in the interior of $\Omega$. For a positive response, the vector of local logarithmic sensitivities is
\begin{equation}
    \vect s(\vect x)=\nabla_{\vect x}\ln y(\vect x)=\frac{\nabla_{\vect x}y(\vect x)}{y(\vect x)}=\left(\frac{\partial\ln y}{\partial\ln\Pi_1},\ldots,\frac{\partial\ln y}{\partial\ln\Pi_d}\right)^{\mathsf T}.
\end{equation}
Each component represents a local power-law exponent, quantifying the relative sensitivity of the response to the corresponding dimensionless input. Since $\vect s(\vect x)$ and $\nabla_{\vect x}y(\vect x)$ have the same direction wherever the gradient is nonzero, the gradient direction characterizes the relative local sensitivities.

Suppose that the response admits an exact reduced representation $y(\vect x)=g(B^{\mathsf T}\vect x)$ over $\Omega$, where $g$ is differentiable. By the chain rule,
\begin{equation}
    \nabla_{\vect x}y(\vect x)=B\nabla_{\vect z}g(\vect z)\in\mathcal S=\operatorname{col}(B),
\end{equation}
where $\vect z=B^{\mathsf T}\vect x$. Consequently, the subspace spanned by the response gradients,
\begin{equation}
    \mathcal G=\operatorname{span}\left\{\nabla_{\vect x}y(\vect x):\vect x\in\operatorname{int}(\Omega)\right\},
\end{equation}
must satisfy $\mathcal G\subseteq\mathcal S$, implying
\begin{equation}
    p=\dim(\mathcal S)\geq\dim(\mathcal G).
\end{equation}
Thus, $\dim(\mathcal G)$ provides a lower bound on the number of independent dimensionless groups required for an exact representation. This subspace inclusion is necessary but not generally sufficient for exact reduction.

In practical physical systems, exact reduction may be too restrictive. We therefore investigate whether fewer dimensionless groups can adequately describe the physical response while preserving its underlying scaling structure. Since response accuracy does not necessarily imply directional agreement, the latter is assessed separately. To compare local scaling directions independently of their magnitudes, we assume that $\nabla_{\vect x}y(\vect x)$ is nonzero almost everywhere with respect to the prescribed measure on $\Omega$ and define
\begin{equation}
    \vect u(\vect x)=\frac{\nabla_{\vect x}y(\vect x)}{\|\nabla_{\vect x}y(\vect x)\|}.
    \label{eq:normalized_gradient}
\end{equation}
For an arbitrary exponent subspace $\mathcal S$ represented by an orthonormal basis $V$, the squared norm of the orthogonal component of $\vect u(\vect x)$ measures the local directional departure,
\begin{equation}
    e(\vect x;V)=\|(I_d-VV^{\mathsf T})\vect u(\vect x)\|^2=1-\|V^{\mathsf T}\vect u(\vect x)\|^2=\sin^2\beta(\vect x;V),
    \label{eq:local_directional_error}
\end{equation}
where $\beta(\vect x;V)\in[0,\pi/2]$ is the angle between the local scaling direction and the exponent subspace. The mean squared directional departure is defined as
\begin{equation}
    D(V)=E_\Omega[e(\vect x;V)]=E_\Omega\left[1-\|V^{\mathsf T}\vect u(\vect x)\|^2\right],
    \label{eq:directional_departure}
\end{equation}
where $E_\Omega$ denotes the expectation with respect to the prescribed probability measure on $\Omega$.

To identify exponent subspaces that best capture the local scaling directions over $\Omega$, we minimize the mean squared directional departure for each subspace dimension $p$,
\begin{equation}
    D_{\min}(p)=\min_{\substack{V\in\mathbb R^{d\times p}\\V^{\mathsf T}V=I_p}}D(V).
    \label{eq:directional_optimization}
\end{equation}
Using the cyclic property of the trace and the linearity of expectation, we obtain
\begin{equation}
    D(V)=1-E_\Omega[\vect u^{\mathsf T}VV^{\mathsf T}\vect u]=1-\operatorname{tr}\left(V^{\mathsf T}E_\Omega[\vect u\vect u^{\mathsf T}]V\right).
\end{equation}
This formulation naturally leads to the direction tensor
\begin{equation}
    T=E_\Omega[\vect u(\vect x)\vect u(\vect x)^{\mathsf T}],
    \label{eq:Tpop}
\end{equation}
which corresponds to the orientation tensor in directional statistics~\citep{fisher1987statistical}, here applied to local scaling directions. Hence,
\begin{equation}
    D(V)=1-\operatorname{tr}(V^{\mathsf T}TV),
    \label{eq:directional_departure_tensor}
\end{equation}
and the optimization problem becomes
\begin{equation}
    D_{\min}(p)=1-\max_{V^{\mathsf T}V=I_p}\operatorname{tr}(V^{\mathsf T}TV).
\end{equation}

The direction tensor $T$ is symmetric and positive semidefinite, with $\operatorname{tr}(T)=E_\Omega[\|\vect u\|^2]=1$. It treats opposite gradient directions equivalently, since they belong to the same exponent subspace. Under a differentiable strictly monotone transformation $\widetilde y=h(y)$ with $h'(y(\vect x))\neq 0$ almost everywhere in $\Omega$, the normalized gradient satisfies $\widetilde{\vect u}=\operatorname{sgn}(h'(y))\vect u$. Consequently, $\widetilde{\vect u}\widetilde{\vect u}^{\mathsf T}=\vect u\vect u^{\mathsf T}$, leaving the direction tensor and the directional optimization problem unchanged.

The eigendecomposition of $T$ is
\begin{equation}
    T=\Phi\Lambda\Phi^{\mathsf T},
\end{equation}
where $\Phi=[\vect\phi_1,\ldots,\vect\phi_d]$ is orthogonal and $\Lambda=\operatorname{diag}(\lambda_1,\ldots,\lambda_d)$, with $\lambda_1\geq\cdots\geq\lambda_d\geq 0$ and $\sum_{i=1}^{d}\lambda_i=1$. Each eigenvalue,
\begin{equation}
    \lambda_i=E_\Omega[(\vect\phi_i^{\mathsf T}\vect u)^2],
\end{equation}
represents the mean squared projection of the local scaling directions onto the corresponding eigenvector. By Ky Fan's maximum principle~\citep{fan1949theorem}, a maximizing basis is $V_p=[\vect\phi_1,\ldots,\vect\phi_p]$, giving
\begin{equation}
    D_{\min}(p)=D(V_p)=1-\sum_{i=1}^{p}\lambda_i=\sum_{i=p+1}^{d}\lambda_i.
    \label{eq:min_directional_departure}
\end{equation}
For a fixed ordered eigenbasis, the corresponding exponent subspaces $\mathcal S_p=\operatorname{col}(V_p)$ form a nested sequence, and $D_{\min}(p)$ is non-increasing with $p$. If $D_{\min}(p)$ exceeds a prescribed tolerance on $D$, no combination of $p$ independent dimensionless groups can satisfy that tolerance. An exact reduction to $p$ groups implies $\operatorname{rank}(T)\leq p$ and hence $D_{\min}(p)=0$, although the converse does not generally hold. For $p<d$, the optimal subspace is unique if $\lambda_p>\lambda_{p+1}$ and non-unique otherwise. The response accuracy attainable using each direction-optimal subspace must therefore be assessed separately.

\subsection{Direction and response criteria}

The minimum directional departure $D_{\min}(p)$ quantifies how closely the local scaling directions are aligned with the direction-optimal exponent subspace of dimension $p$. However, a small directional departure does not necessarily indicate strong subspace concentration, as it may also result from retaining a large fraction of the original dimensions. Since the eigenvalues of $T$ are ordered and sum to unity, the minimum directional departure satisfies
\begin{equation}
    0\leq D_{\min}(p)\leq\frac{d-p}{d},
    \qquad 1\leq p<d.
\end{equation}
The upper bound is attained if and only if $T=T_{\mathrm{iso}}$, where $T_{\mathrm{iso}}=I_d/d$ denotes the second-order isotropic reference state. Using this upper bound as a reference, we define a normalized measure of directional concentration as
\begin{equation}
    C_p=1-\frac{d}{d-p}D_{\min}(p).
    \label{eq:directional_concentration}
\end{equation}
By construction, $C_p\in[0,1]$, with $C_p=1$ corresponding to complete concentration of the local scaling directions within a $p$-dimensional exponent subspace almost everywhere and $C_p=0$ corresponding to second-order isotropy.

For reduction from two dimensionless inputs to one, the directional criterion assesses whether the local scaling directions are concentrated around a common axis. In directional statistics, the axial circular spread quantifies such concentration while treating opposite directions as equivalent~\citep{fisher1993statistical,mardia2000directional}. It is defined as $\sqrt{-\frac{1}{2}\ln R_\alpha}$, where $R_\alpha=|E_\Omega[\exp(2\mathrm{i}\alpha)]|$ is the axial mean resultant length and $\alpha$ denotes the orientation angle of the local scaling direction. For $d=2$ and $p=1$, the normalized directional concentration satisfies $C_1=R_\alpha$. Motivated by this measure, we define a generalized angular spread for exponent subspaces of arbitrary dimension as
\begin{equation}
    \sigma_p^2=-\frac{d-p}{d}\ln C_p
    =-\frac{d-p}{d}\ln\left(1-\frac{d}{d-p}D_{\min}(p)\right),
    \qquad 1\leq p<d.
    \label{eq:sigma}
\end{equation}
The prefactor $(d-p)/d$ is chosen such that $\sigma_p^2\approx D_{\min}(p)$ when $dD_{\min}(p)/(d-p)\ll 1$. For small local angular departures, this gives $\sigma_p\approx\sqrt{E_\Omega[\beta(\vect x;V_p)^2]}$, providing an approximate root-mean-square angular interpretation. Moreover, the logarithmic transformation increasingly penalizes the loss of directional concentration as $C_p$ approaches zero, with $\sigma_p=\infty$ at $C_p=0$. Equation~\eqref{eq:sigma} gives the angular spread in radians, whereas the reported spreads and angular tolerances are expressed in degrees. Given a prescribed tolerance $\tau_1$ on the angular spread, the directional criterion is
\begin{equation}
    \sigma_p\leq\tau_1.
    \label{eq:direction_criterion}
\end{equation}
The directional criterion assesses the ability of the retained exponent subspace to accommodate the local scaling directions of the original response, rather than the pointwise gradient accuracy of a particular fitted correlation.

Satisfying the directional criterion alone does not ensure that the retained dimensionless groups can accurately represent the physical response. Different combinations of the original dimensionless inputs may yield the same values of the retained groups but different physical responses. Such differences cannot be captured by a correlation based solely on the retained groups. We therefore introduce a complementary response criterion based on the best attainable accuracy of the reduced representation. For an exponent subspace represented by an orthonormal basis $V$, we define the minimum normalized response error as
\begin{equation}
    \rho(V)=\frac{\displaystyle\inf_g\left(E_\Omega\left[\left(y(\vect x)-g(V^{\mathsf T}\vect x)\right)^2\right]\right)^{1/2}}{\operatorname{sd}_\Omega(y)},
    \label{eq:response_error}
\end{equation}
where the infimum is taken over all measurable functions $g$ satisfying $E_\Omega[|g(V^{\mathsf T}\vect x)|^2]<\infty$, and $\operatorname{sd}_\Omega(y)$ is the standard deviation of the response over $\Omega$, assumed to be finite and nonzero. The definition is independent of any particular functional form or fitting method. For the direction-optimal exponent subspace represented by $V_p$, we define $\rho_p=\rho(V_p)$. Given a prescribed tolerance $\tau$ on the normalized response error, the response criterion is
\begin{equation}
    \rho_p\leq\tau.
    \label{eq:response_criterion}
\end{equation}

The two criteria are evaluated on the same direction-optimal exponent subspace $\mathcal S_p$. For a fixed ordered eigenbasis of $T$, we seek the smallest dimension along the nested sequence of direction-optimal subspaces that satisfies both prescribed tolerances. Accordingly, the effective number of dimensionless groups is defined as
\begin{equation}
    k_{\mathrm{eff}}(\tau_1,\tau)=
    \min\left\{p\in\{1,\ldots,d\}:
    \sigma_p\leq\tau_1,\ \rho_p\leq\tau\right\},
    \label{eq:effective_number}
\end{equation}
where $\sigma_d=\rho_d=0$ for the unreduced representation, ensuring that $k_{\mathrm{eff}}\leq d$. The tolerances $\tau_1$ and $\tau$ specify the required accuracy of the reduction in terms of local scaling structure and response representation, respectively. The corresponding effective exponent subspace is
\begin{equation}
    \mathcal S_{\mathrm{eff}}=\operatorname{col}(V_{k_{\mathrm{eff}}}),
\end{equation}
and the retained dimensionless groups associated with the selected eigenbasis are
\begin{equation}
    \widehat{\Pi}_j=\prod_{i=1}^{d}\Pi_i^{(V_{k_{\mathrm{eff}}})_{ij}},
    \qquad j=1,\ldots,k_{\mathrm{eff}}.
    \label{eq:effective_groups}
\end{equation}

\subsection{What the two criteria establish}
\label{sec:twocriteria}

The directional criterion alone cannot determine the accuracy attainable by a reduced response representation. To illustrate this, we consider a continuous-domain extension of the test fields introduced by \citet{yan2026equalresponse},
\begin{equation}
    y_m(x_1,x_2)=1+x_2+\frac{A}{2\pi m}\sin(2\pi m x_1),
    \qquad A=1.481,\quad m\in\mathbb N^+,
    \label{eq:counter_example}
\end{equation}
over $\Omega=[0,1]^2$ with a uniform probability measure. The response gradients are
\begin{equation}
    \nabla_{\vect x}y_m=
    \begin{pmatrix}
        A\cos(2\pi m x_1)\\
        1
    \end{pmatrix}.
\end{equation}
Under the uniform probability measure, averaging over $m$ complete oscillation periods is equivalent to averaging over a single period. The gradient distribution, and hence any statistic depending solely on it, including the direction tensor and the gradient covariance matrix, is therefore independent of $m$. Direct integration gives
\begin{equation}
    T_m=
    \begin{pmatrix}
        1-\dfrac{1}{\sqrt{1+A^2}} & 0\\
        0 & \dfrac{1}{\sqrt{1+A^2}}
    \end{pmatrix}.
\end{equation}
The eigenvalues are $\lambda_1\approx0.560$ and $\lambda_2\approx0.440$, giving the common direction-optimal basis $V_1=(0,1)^{\mathsf T}$ and angular spread $\sigma_1\approx59.09^\circ$.

Despite the identical directional statistics, the best attainable response accuracy varies with $m$. Since the reduced coordinate is $V_1^{\mathsf T}\vect x=x_2$, the optimal reduced response in the mean squared error sense is the conditional expectation $g_m^*(x_2)=E_\Omega[y_m\mid x_2]=1+x_2$. The resulting minimum mean squared error and response variance are
\begin{equation}
    E_\Omega[(y_m-g_m^*)^2]=\frac{A^2}{8\pi^2m^2},
    \qquad
    \operatorname{Var}_\Omega(y_m)=\frac{1}{12}+\frac{A^2}{8\pi^2m^2}.
\end{equation}
Accordingly, the minimum normalized response error is
\begin{equation}
    \rho_1(m)=\sqrt{\frac{3A^2}{2\pi^2m^2+3A^2}}.
    \label{eq:counter_example_rho}
\end{equation}
For $m=1,4,16$, the resulting response errors are approximately $0.5000$, $0.1429$, and $0.0361$, respectively, despite the identical direction tensors and angular spreads. Thus, the response criterion cannot be replaced by statistics of the gradient distribution alone.

Conversely, as $m\to\infty$, the response error $\rho_1(m)$ approaches zero, whereas the angular spread remains unchanged. Although the response variation along $x_1$ becomes arbitrarily small, the ratio of the local logarithmic sensitivities, $(\partial\ln y_m/\partial x_1)/(\partial\ln y_m/\partial x_2)=A\cos(2\pi m x_1)$, continues to vary between $-A$ and $A$. The one-group representation, which depends only on $x_2$, cannot capture this variation in relative sensitivities. Thus, a dimensionless correlation may accurately reproduce the response without adequately capturing its local scaling behavior. The two criteria assess these complementary requirements.

\emph{Proposition (Monotonicity).} Along the nested sequence of direction-optimal exponent subspaces constructed from a fixed ordered eigenbasis of $T$, both $\sigma_p$ and $\rho_p$ are non-increasing with $p$.

\emph{Proof.} From the definition of directional concentration,
\begin{equation}
    C_p=1-\frac{d}{d-p}\sum_{i=p+1}^{d}\lambda_i.
\end{equation}
Since the eigenvalues are ordered, increasing $p$ removes the largest of the discarded eigenvalues, so their mean is non-increasing. Consequently, $C_{p+1}\geq C_p$ for $1\leq p\leq d-2$. For $C_p>0$, it follows that
\begin{equation}
    \sigma_{p+1}^2
    =-\frac{d-p-1}{d}\ln C_{p+1}
    \leq\frac{d-p-1}{d-p}\sigma_p^2
    \leq\sigma_p^2.
\end{equation}
The inequality $\sigma_{p+1}\leq\sigma_p$ also holds when $C_p=0$, since $\sigma_p=\infty$, and for $p=d-1$, since $\sigma_d=0$. Furthermore, owing to the nestedness of the exponent subspaces, every function of $V_p^{\mathsf T}\vect x$ is also a function of $V_{p+1}^{\mathsf T}\vect x$. Increasing $p$ therefore enlarges the admissible function space without increasing the minimum response error, implying $\rho_{p+1}\leq\rho_p$. \hfill$\square$

Consequently, if both criteria are satisfied at dimension $p$, they remain satisfied at all higher dimensions along the nested sequence. The effective number of dimensionless groups can therefore be identified by sequentially evaluating the two criteria and stopping at the first dimension that satisfies both prescribed tolerances. When $k_{\mathrm{eff}}>1$, if the preceding dimension fails the directional criterion based on exact domain averages, no alternative choice of group exponents at that or any smaller dimension can satisfy the scaling requirement. In this case, the identified group count is the minimum required to satisfy both the scaling and response requirements. Failure of the response criterion alone, however, does not rule out alternative group combinations of the same dimension.

The direction tensor is closely related to the gradient covariance matrix used in active subspace methods~\citep{constantine2014active,constantine2017data}. Provided that $E_\Omega[\|\nabla_{\vect x}y\|^2]<\infty$, the latter is defined as
\begin{equation}
    C=E_\Omega[\nabla_{\vect x}y\nabla_{\vect x}y^{\mathsf T}]
    =E_\Omega[\|\nabla_{\vect x}y\|^2\vect u\vect u^{\mathsf T}].
\end{equation}
While the leading eigenvectors of $T$ minimize the directional departure $D(V)$, those of $C$ minimize
\begin{equation}
    E_\Omega[\|\nabla_{\vect x}y\|^2\sin^2\beta(\vect x;V)]
\end{equation}
over all orthonormal bases $V$ of dimension $p$. Thus, active subspaces assign greater weight to regions with larger gradient magnitudes, whereas the direction tensor characterizes the alignment of local scaling directions independently of their magnitudes. This distinction is important for identifying dimensionless scaling relations, for which the relative sensitivities to the dimensionless inputs are of interest independently of the overall sensitivity magnitude.

Conversely, the gradient covariance matrix provides a connection to response approximation accuracy. Under appropriate Poincar\'e inequality assumptions, the minimum mean squared response error on an active subspace is bounded above by a constant times the sum of the discarded eigenvalues of $C$~\citep{constantine2014active}. However, as demonstrated by the counterexample above, identical gradient covariance matrices can correspond to different minimum response errors. Our framework therefore selects the exponents of the combined dimensionless groups according to their ability to accommodate the observed variation in relative sensitivities, and separately assesses whether these groups can reproduce the physical response to the required accuracy.

\subsection{Estimating \texorpdfstring{$k_{\mathrm{eff}}$}{k-eff} from data}
\label{sec:estimation}

The preceding formulation is based on domain-level quantities, which generally need to be estimated from a finite number of response and gradient evaluations. The numerical procedure consists of the following five steps.

\begin{enumerate}

    \item \emph{Response and gradient evaluations.}

    Consider $N$ sample points $\vect x_j\in\Omega$, with the corresponding responses $y_j=y(\vect x_j)$ and gradients $\nabla_{\vect x}y(\vect x_j)$, for $j=1,\ldots,N$. The sample locations are drawn independently from the prescribed probability measure on $\Omega$. When only response evaluations are available, the gradient at each sample point can be approximated by central differences,
    \begin{equation}
        \frac{\partial y}{\partial x_i}(\vect x_j)
        \approx
        \frac{y(\vect x_j+h_i\vect e_i)-y(\vect x_j-h_i\vect e_i)}{2h_i},
        \qquad i=1,\ldots,d,
    \end{equation}
    where $\vect e_i$ is the $i$th coordinate unit vector and $h_i$ is the perturbation step. Including the response at each sample point, this procedure requires $N(2d+1)$ response evaluations. In the present study, $h_i$ is set to $10^{-5}$ times the half-width of $\Omega$ along the $i$th coordinate. Central differences require the response to be evaluable at both perturbed locations. When such evaluations are not available near the domain boundary, appropriate one-sided differences may be employed.

    \item \emph{Estimation of the directional criterion.}

    The direction tensor is estimated from the available gradient evaluations as
    \begin{equation}
        T=\frac{1}{N}\sum_{j=1}^{N}\vect u_j\vect u_j^{\mathsf T},
        \qquad
        \vect u_j=\frac{\nabla_{\vect x}y(\vect x_j)}
        {\|\nabla_{\vect x}y(\vect x_j)\|}.
        \label{eq:estimated_tensor}
    \end{equation}
    The sample tensor is diagonalized once. For each candidate number of dimensionless groups $p=1,\ldots,d-1$, the leading $p$ eigenvectors form the estimated direction-optimal exponent basis $V_p=[\vect\phi_1,\ldots,\vect\phi_p]$, and the minimum directional departure is estimated as
    \begin{equation}
        D_{\min}(p)=\sum_{i=p+1}^{d}\lambda_i.
    \end{equation}
    The corresponding angular spread $\sigma_p$ is then obtained from Eq.~\eqref{eq:sigma}.

    \item \emph{Estimation of the response criterion.}

    To assess the response accuracy attainable with $p$ dimensionless groups, we project the sample points onto the reduced coordinates $V_p^{\mathsf T}\vect x_j$ and approximate the response function by a polynomial of total degree $t$ using least squares. The reduced coordinates are standardized componentwise before fitting to improve numerical conditioning. Let $r_j$ denote the residuals evaluated on the fitting samples, $n_c=\binom{p+t}{t}$ the number of polynomial coefficients, and $s_y$ the sample standard deviation of the responses. The normalized response error is estimated as
    \begin{equation}
        \hat\rho_p=\frac{1}{s_y}
        \sqrt{\frac{1}{N-n_c}\sum_{j=1}^{N}r_j^2}.
        \label{eq:estimated_response_error}
    \end{equation}
    The polynomial degree is selected adaptively from $t=2,3,5,8,12$ in ascending order, subject to $n_c\leq N/2$ to limit the complexity of the fitted response function. An increase in degree is accepted only if it reduces $\hat\rho_p$ by at least $5\%$ relative to the current fit. Otherwise, the procedure terminates and retains the preceding degree. The present implementation assumes that the sample size permits at least a quadratic polynomial fit at each candidate dimension. Unlike the theoretical response error $\rho_p$, which permits any admissible response function, $\hat\rho_p$ reflects both the information lost through dimensionless-group reduction and the limitations of finite sampling and polynomial approximation. Consequently, the monotonicity of $\rho_p$ does not necessarily carry over to $\hat\rho_p$.

    \item \emph{Identification of effective dimensionless groups.}

    The effective number of dimensionless groups is estimated by selecting the smallest $p$ for which $\sigma_p\leq\tau_1$ and $\hat\rho_p\leq\tau$. If all candidates with $p<d$ have been evaluated and fail at least one criterion, the original $d$ dimensionless groups are retained. For a selected dimension $k=k_{\mathrm{eff}}<d$, the columns of $WV_k$ give the exponents of the retained groups in terms of the original dimensional variables,
    \begin{equation}
        \widehat{\Pi}_\ell=\prod_{i=1}^{m}q_i^{(WV_k)_{i\ell}},
        \qquad \ell=1,\ldots,k.
    \end{equation}
    The eigenvalue gap $\lambda_k-\lambda_{k+1}$ is also reported for $k<d$ as an indicator of the sensitivity of the identified exponent subspace to sampling variability.

    \item \emph{Assessment of sampling variability.}

    Even for a deterministic response, finite sampling introduces uncertainty into the estimated scaling directions and response errors. For independently sampled locations, we assess this sampling variability by bootstrap resampling~\citep{efron1979bootstrap}. Each bootstrap sample consists of $N$ observations drawn with replacement from the original dataset, keeping each sample location, response, and gradient together. The direction tensor, candidate exponent subspaces, and angular spreads are recomputed for each bootstrap sample, and the polynomial fitting procedure is repeated to estimate the corresponding response errors. We use 1000 bootstrap replicates for $\sigma_p$ and 200 for $\hat\rho_p$. The 2.5th and 97.5th percentiles provide nominal $95\%$ intervals, while the point estimates are obtained from the original dataset. No additional response or gradient evaluations are required.

    The bootstrap intervals are used to identify cases in which the estimated number of dimensionless groups is sensitive to sampling variability. A possible increase in the selected dimension is flagged if $k_{\mathrm{eff}}<d$ and either interval at $k_{\mathrm{eff}}$ contains its corresponding tolerance. A possible decrease is flagged if, at any smaller dimension, the interval for each failed criterion contains its corresponding tolerance. In either case, the selection is reported as \emph{on the boundary}. These intervals characterize the sampling variability of the individual criteria rather than providing a joint confidence interval for $k_{\mathrm{eff}}$. Additional samples may help resolve such decisions.

\end{enumerate}

The construction of the direction tensor requires $O(Nd^2)$ operations, and its eigendecomposition requires $O(d^3)$ operations. The computational cost of response reconstruction depends on the number of polynomial coefficients, $n_c=\binom{p+t}{t}$, which increases with the retained dimension and polynomial degree. The overall computational cost therefore depends on both the cost of response evaluations and the complexity of the selected response approximation.

\section{Results and Discussion}

We apply the proposed method to three physical systems: rough-pipe flow, turbulent heat transfer in tubes, and sphere drag in continuum and rarefied flow. These systems exhibit different dependencies on their dimensionless inputs across physical regimes. We examine whether the method recovers the known limiting dependencies and how the number and form of the effective dimensionless groups change over finite parameter domains.

Unless otherwise stated, the angular tolerance is $\tau_1=4^\circ$ and the normalized response error tolerance is $\tau=0.05$. Estimates are obtained using $N=2000$ sample points drawn uniformly in logarithmic input coordinates, and the reported intervals are nominal $95\%$ bootstrap intervals.

\subsection{Rough-pipe flow}
\label{sec:roughpipe}

For fully developed pipe flow, the dependence of the Darcy friction factor $f_D$ on the Reynolds number $Re$ and relative roughness $\varepsilon/D$ varies across flow regimes. Under the classical laminar-flow relation, $f_D$ depends only on $Re$, whereas in the fully rough turbulent limit it depends only on $\varepsilon/D$~\citep{tan2011dimensional,moody1944friction}. In the transitionally rough turbulent regime, both viscous and roughness effects contribute to pipe friction, and their relative importance varies with the flow conditions. We use this benchmark, which has also been studied in earlier work~\citep{constantine2017data}, to examine whether the method recovers the known one-group dependencies in the limiting regimes and whether a single combined dimensionless group remains sufficient in the transitionally rough regime.

For a circular pipe of diameter $D$ and roughness height $\varepsilon$, the two dimensionless inputs are the Reynolds number $Re=\rho UD/\mu$ and the relative roughness $\varepsilon/D$, where $U$ is the bulk mean velocity, $\rho$ is the fluid density, and $\mu$ is the dynamic viscosity. The response is the Darcy friction factor $f_D=-D(dp/dx)/(\tfrac12\rho U^2)$, where $dp/dx$ is the axial pressure gradient. Table~\ref{tab:pipe_regimes} lists the three parameter domains. In the laminar regime, $f_D=64/Re$. In the two turbulent regimes, $f_D$ is computed from the Colebrook--White relation~\citep{colebrook1939turbulent},
\begin{equation}
    \frac{1}{\sqrt{f_D}}=-2\log_{10}\left(\frac{\varepsilon/D}{3.7}+\frac{2.51}{Re\sqrt{f_D}}\right).
\end{equation}

\begin{table}[htbp]
    \centering
    \caption{Reynolds-number and relative-roughness ranges for pipe flow.}
    \label{tab:pipe_regimes}
    \begin{tabular}{lll}
        \toprule
        Regime & $Re$ & $\varepsilon/D$ \\
        \midrule
        Low $Re$    & $[10^{2}, 2\times10^{3}]$          & $[10^{-3},5\times10^{-2}]$        \\
        Medium $Re$ & $[10^{4}, 10^{5}]$                 & $[2\times10^{-3},2\times10^{-2}]$  \\
        High $Re$   & $[5\times10^{6},5\times10^{7}]$   & $[2\times10^{-3},5\times10^{-2}]$  \\
        \bottomrule
    \end{tabular}
\end{table}

Under the prescribed laminar-flow relation, $f_D=64/Re$ is independent of the relative roughness. The response gradients in logarithmic input coordinates are therefore aligned with the Reynolds-number axis throughout the domain, giving $T=\operatorname{diag}(1,0)$ and $\vect\phi_1=(1,0)^{\mathsf T}$. With $\sigma_1=0^\circ$ and $\hat\rho_1<10^{-10}$, both criteria are satisfied, yielding $k_{\mathrm{eff}}=1$ and recovering $Re$ as the sole effective dimensionless group.

The roughness term in the Colebrook--White relation dominates at high $Re$ over the prescribed domain, leaving only a weak dependence of $f_D$ on $Re$. The eigenvalues of $T$ are $0.999999$ and $7.3\times10^{-7}$, with the leading eigenvector approximately given by $\vect\phi_1=(-0.0007,1)^{\mathsf T}$. The angular spread is $\sigma_1=0.049^\circ$ (interval $[0.046^\circ,0.052^\circ]$), and the normalized response error is $\hat\rho_1=4.5\times10^{-4}$ (interval $[4.3,4.8]\times10^{-4}$). Both criteria are satisfied, yielding $k_{\mathrm{eff}}=1$ with the effective dimensionless group $Re^{-0.0007}\varepsilon/D$. The small Reynolds-number exponent reflects the weak residual dependence on $Re$ over the finite parameter domain, consistent with the fully rough limit in which $f_D$ depends only on $\varepsilon/D$.

Both viscous and roughness effects contribute significantly to pipe friction in the transitionally rough regime. The eigenvalues of $T$ are $0.9338$ and $0.0662$, and the leading eigenvector $\vect\phi_1=(-0.309,0.951)^{\mathsf T}$ gives the candidate dimensionless group $Re^{-0.325}\varepsilon/D$. However, even for this direction-optimal group, the angular spread is $\sigma_1=15.27^\circ$ (interval $[14.76^\circ,15.78^\circ]$), well above the prescribed tolerance of $4^\circ$. The results therefore indicate that a single combination of $Re$ and $\varepsilon/D$ is insufficient to capture the local scaling structure over this domain.

\begin{figure}[H]
    \centering
    \includegraphics[width=0.6\linewidth]{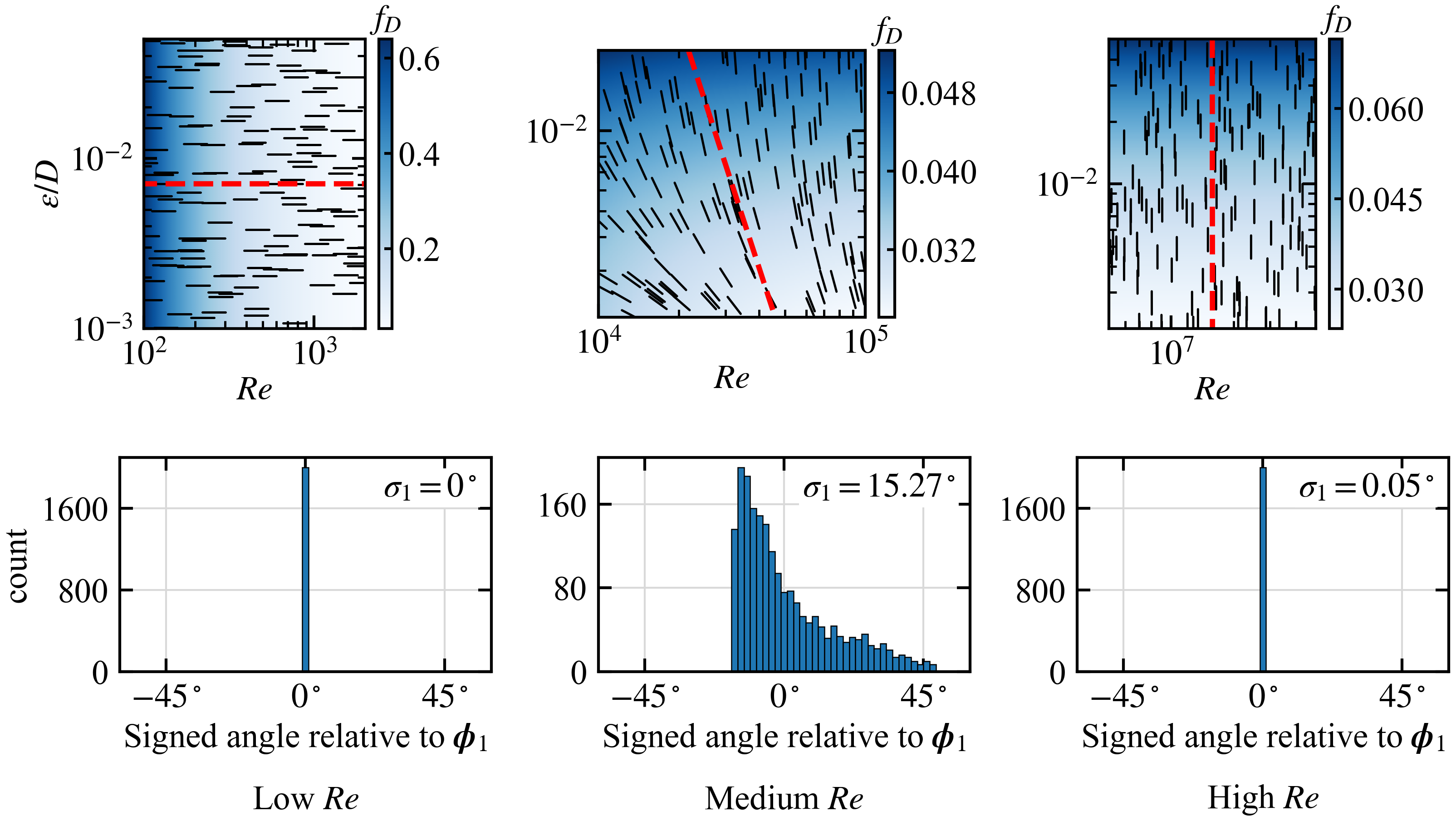}
    \caption{Gradient directions of $f_D$ for the low-, medium- and high-$Re$ regimes in Table~\ref{tab:pipe_regimes}, from left to right. The upper panels use equal decade lengths on both axes to preserve angles. Black segments show $\vect u$ at 150 of the $N=2000$ sample points, and the red dashed line gives the leading direction $\vect\phi_1$. The lower panels show the angular spread $\sigma_1$ and the signed angles to $\vect\phi_1$ for all $2000$ points in $2^\circ$ bins.}
    \label{fig:pipe_regimes}
\end{figure}

\begin{figure}[H]
    \centering
    \includegraphics[width=0.6\linewidth]{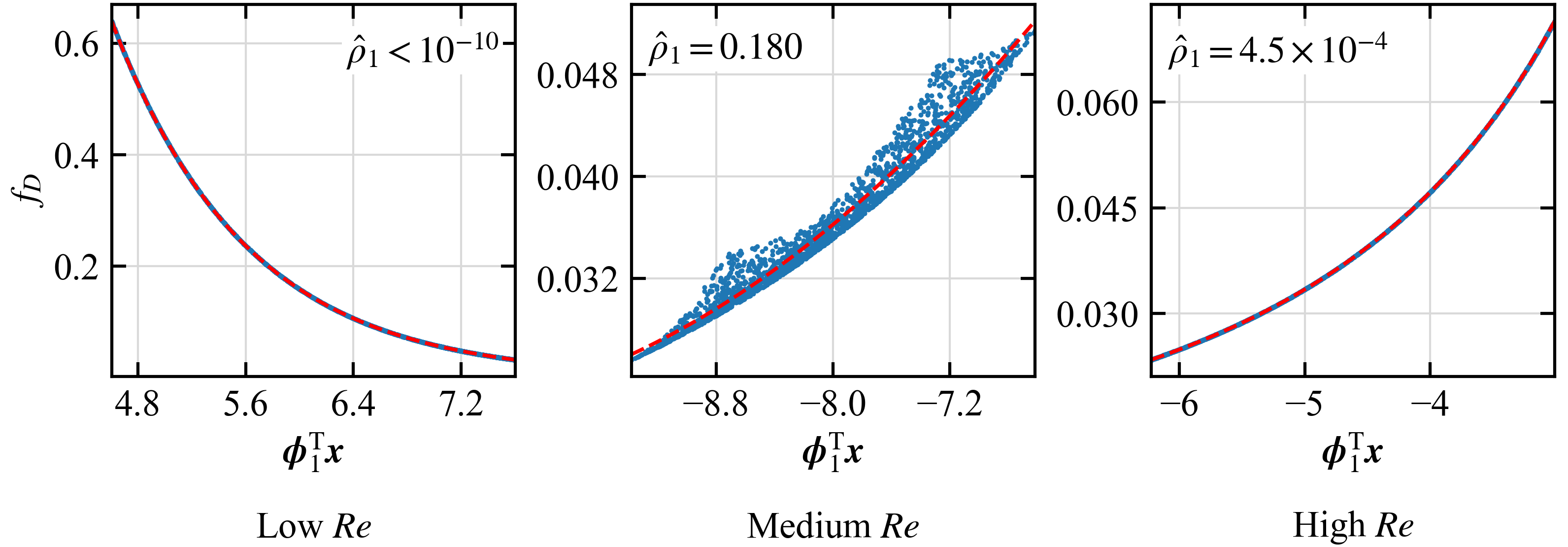}
    \caption{One-group response collapse along the leading eigendirection $\vect\phi_1$ for the three rough-pipe regimes. Blue points denote sampled responses plotted against $\vect\phi_1^{\mathsf T}\vect x$, and red dashed lines denote the polynomial fit used to compute the one-group residual $\hat\rho_1$.}
    \label{fig:pipe_collapse}
\end{figure}

The upper middle panel of Fig.~\ref{fig:pipe_regimes} shows that the gradient directions approach the relative-roughness axis as either $Re$ or $\varepsilon/D$ increases, reflecting the increasing influence of roughness relative to viscous effects. The variation in relative sensitivities across this domain prevents a single fixed exponent ratio from adequately capturing the local scaling structure. The middle panel of Fig.~\ref{fig:pipe_collapse} also shows considerable scatter in $f_D$ when plotted against the reduced coordinate $\vect\phi_1^{\mathsf T}\vect x$. The normalized response error $\hat\rho_1=0.180$ (interval $[0.169,0.189]$) exceeds the prescribed tolerance of $0.05$. Both criteria therefore support retaining the two original dimensionless groups, giving $k_{\mathrm{eff}}=2$.

\subsection{Turbulent heat transfer in tubes}
\label{sec:gnielinski}

The Gnielinski correlation for turbulent heat transfer in tubes includes an entrance correction that accounts for the dependence of the Nusselt number on tube length. We compare short and long tubes over the same Reynolds and Prandtl number ranges to examine how this length dependence affects the number of effective dimensionless groups, even when a reduced correlation satisfies the response criterion. The explicit form of the correlation also allows us to check the reduction decisions by numerical quadrature and assess the sampling variability of the identified group counts and exponents.

For a tube of length $L$ and diameter $D$, the dimensionless response is the Nusselt number $Nu=\bar h D/k$, where $\bar h$ is the mean heat-transfer coefficient and $k$ is the thermal conductivity of the fluid. The three dimensionless inputs are the Reynolds number $Re$, the Prandtl number $Pr=\mu c_p/k$, and the length-to-diameter ratio $L/D$, where $c_p$ is the specific heat capacity at constant pressure. For $10^{4}\leq Re\leq10^{6}$, $0.1\leq Pr\leq1000$, and $D/L\leq1$, we use the Gnielinski correlation~\citep{gnielinski2010g1},
\begin{align}
    Nu &= \frac{(\xi/8)\,Re\,Pr}{1+12.7\sqrt{\xi/8}\left(Pr^{2/3}-1\right)}\left[1+\left(\frac{D}{L}\right)^{2/3}\right],\nonumber\\
    \xi &=\left(1.8\log_{10}Re-1.5\right)^{-2}.
    \label{eq:gnielinski}
\end{align}

In Eq.~\eqref{eq:gnielinski}, the dependence on $Re$ and $Pr$ is coupled through the friction factor $\xi$ in the denominator, whereas the length-to-diameter ratio enters only through the multiplicative entrance correction $1+(D/L)^{2/3}$. The logarithmic sensitivity of $Nu$ to $L/D$ is therefore
\begin{equation}
    \frac{\partial\ln Nu}{\partial\ln(L/D)}=-\frac{2}{3}\frac{(L/D)^{-2/3}}{1+(L/D)^{-2/3}}.
\end{equation}
The magnitude of this sensitivity decreases from $0.258$ at $L/D=2$ to $0.046$ at $L/D=50$ and $0.030$ at $L/D=100$. Since the entrance correction is multiplicative, increasing $L/D$ reduces the magnitude of the length component of the logarithmic sensitivity vector without affecting the other two components at fixed $Re$ and $Pr$.

\begin{figure}[!htbp]
    \centering
    \includegraphics[width=140mm]{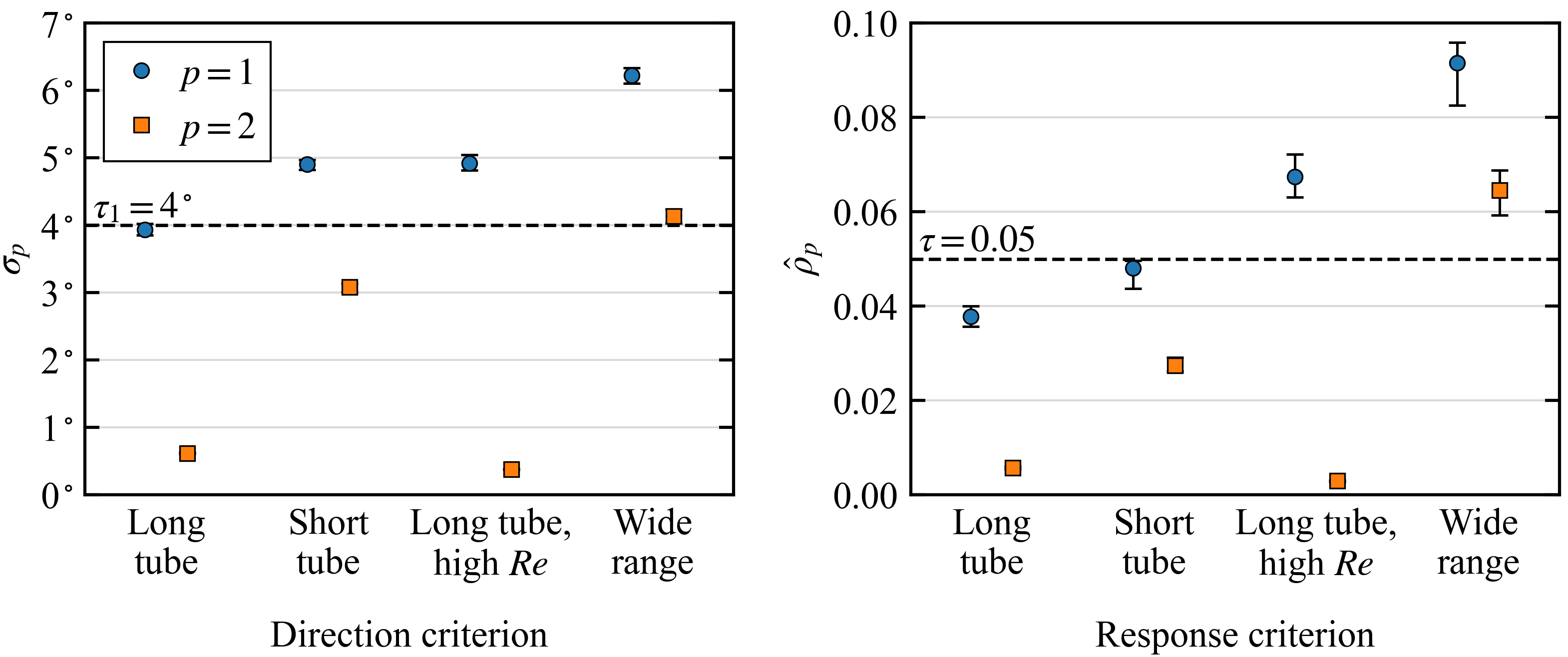}
    \caption{Angular spread $\sigma_p$ (left) and fitted residual $\hat\rho_p$ (right) for the four Gnielinski regimes. Circles and squares denote $p=1$ and $p=2$, respectively. Error bars show 95\% bootstrap intervals. Dashed lines indicate the prescribed tolerances.}
    \label{fig:gn_criteria}
\end{figure}

The first two regimes in Table~\ref{tab:gn_windows} differ only in their $L/D$ ranges, allowing the effect of the entrance correction to be examined independently of changes in the $Re$ and $Pr$ ranges. Figure~\ref{fig:gn_criteria} presents the angular spreads and normalized response errors for all four regimes, while Table~\ref{tab:gn_groups} reports the identified effective dimensionless groups and their subspace stability. Although the leading eigenvalue of $T$ is at least $0.988$ in all four regimes, the effective number of dimensionless groups ranges from one to three. A large leading eigenvalue therefore does not necessarily imply that a single dimensionless group is sufficient at the prescribed tolerances.

\begin{table}[H]
    \centering
    \caption{Input ranges for the four tube heat-transfer regimes.}
    \label{tab:gn_windows}
    \begin{tabular}{llll}
        \toprule
        Parameter regime & $Re$ & $Pr$ & $L/D$ \\
        \midrule
        Long tube & $[10^{4},10^{5}]$ & $[0.7,10]$ & $[50,500]$ \\
        Short tube & $[10^{4},10^{5}]$ & $[0.7,10]$ & $[2,20]$ \\
        Long tube, high $Re$ & $[10^{5},10^{6}]$ & $[1,100]$ & $[100,1000]$ \\
        Wide range & $[10^{4},10^{5}]$ & $[0.7,100]$ & $[2,200]$ \\
        \bottomrule
    \end{tabular}
\end{table}

\begin{table}[t]
    \centering
    \small
    \setlength{\tabcolsep}{4pt}
    \renewcommand{\arraystretch}{1.35}
    \caption{Identified effective dimensionless groups and subspace stability in the four Gnielinski regimes ($N=2000$). The group exponents correspond to the eigenvector basis. $\theta_{95}$ is the 95th percentile of the largest principal angle between bootstrap and sample subspaces.}
    \label{tab:gn_groups}
    \begin{tabularx}{\textwidth}{
        @{}l c c c
        >{\centering\arraybackslash}X@{}
    }
        \toprule
        regime & $k_{\mathrm{eff}}$ & $\lambda_k-\lambda_{k+1}$ & $\theta_{95}$ & Effective dimensionless groups \\
        \midrule
        Long tube & 1 & $0.991$ & $0.17^\circ$ & $\hat\Pi_1=Re^{0.862}Pr^{0.506}(L/D)^{-0.026}$ \\
        \addlinespace[5pt]
        Short tube & 2 & $1.5\times10^{-3}$ & $5.45^\circ$ & $\hat\Pi_1 = Re^{0.850}Pr^{0.501}(L/D)^{-0.165} \quad \hat\Pi_2 = Re^{-0.502}Pr^{0.864}(L/D)^{0.038}$ \\
        \addlinespace[5pt]
        Long tube, high $Re$ & 2 & $7.3\times10^{-3}$ & $0.18^\circ$ & $\hat\Pi_1 = Re^{0.884}Pr^{0.467}(L/D)^{-0.016} \quad \hat\Pi_2 = Re^{-0.467}Pr^{0.884}(L/D)^{0.003}$ \\
        \addlinespace[5pt]
        Wide range & 3 & --- & --- & Original groups $Re$, $Pr$, and $L/D$ are retained. \\
        \bottomrule
    \end{tabularx}
\end{table}

For the long-tube regime, both criteria are satisfied at $p=1$, with $\sigma_1=3.94^\circ$ and $\hat\rho_1=0.0378$, yielding $k_{\mathrm{eff}}=1$. Setting the Reynolds-number exponent to unity gives the effective dimensionless group
\begin{equation}
    \hat\Pi_1^{1/0.862}=Re\,Pr^{0.587}(L/D)^{-0.030}.
\end{equation}
The small magnitude of the length exponent is consistent with the weak entrance correction in this regime. The ratio of the logarithmic sensitivities to $Pr$ and $Re$ varies between $0.45$ and $0.82$ across the domain, whereas the identified group imposes a fixed exponent ratio of $0.587$. The resulting one-group representation is therefore approximate rather than exact. Although both criteria are satisfied, the bootstrap interval for $\sigma_1$, $[3.85^\circ,4.02^\circ]$, crosses the prescribed tolerance of $4^\circ$, and the selection is classified as \emph{on the boundary}.

Compared with the long-tube regime, the stronger entrance correction in short tubes increases the relative influence of $L/D$ on $Nu$. This is reflected in the increase in the magnitude of the length component of the leading eigenvector from $0.026$ to $0.165$. The one-group representation still satisfies the response criterion, with $\hat\rho_1=0.0480$ (interval $[0.0437,0.0496]$). However, the corresponding angular spread is $\sigma_1=4.90^\circ$ (interval $[4.82^\circ,4.97^\circ]$), exceeding the prescribed directional tolerance of $4^\circ$.

A single-group representation of the form $Nu=g(Re^aPr^b(L/D)^c)$ constrains the logarithmic sensitivity vector to a fixed exponent direction wherever the response gradient is nonzero,
\begin{equation}
    \left(
    \frac{\partial\ln Nu}{\partial\ln Re},
    \frac{\partial\ln Nu}{\partial\ln Pr},
    \frac{\partial\ln Nu}{\partial\ln(L/D)}
    \right)^{\mathsf T}
    \parallel(a,b,c)^{\mathsf T}.
\end{equation}
Although the exponents can be adjusted, their ratios remain fixed across the domain. Even the direction-optimal combination cannot accommodate the variation in relative sensitivities within the prescribed tolerance. Retaining two dimensionless groups allows the local scaling directions to vary within a two-dimensional exponent subspace, yielding $\sigma_2=3.08^\circ$ and $\hat\rho_2=0.0275$. Both criteria are now satisfied, giving $k_{\mathrm{eff}}=2$. As shown in Table~\ref{tab:gn_groups}, the identified reduction combines all three original dimensionless inputs into two effective groups rather than directly eliminating one of the original inputs.

Two dimensionless groups are also required for long tubes at high $Re$, but the underlying scaling structure differs from that of short tubes. Although the entrance correction is weak throughout this domain ($L/D\geq100$), the relative sensitivities to $Re$ and $Pr$ vary sufficiently for the one-group representation to fail both criteria, with $\sigma_1=4.92^\circ$ and $\hat\rho_1=0.0674$. Retaining two groups gives $\sigma_2=0.38^\circ$ and $\hat\rho_2=0.0030$, yielding $k_{\mathrm{eff}}=2$. The small length exponents of both retained groups in Table~\ref{tab:gn_groups} are consistent with the weak entrance correction, and the identified exponent subspace lies close to the $(\ln Re,\ln Pr)$ coordinate plane. Thus, despite having the same effective number of dimensionless groups as the short-tube regime, this regime exhibits a much weaker dependence on tube length.

Over the wider ranges of $Pr$ and $L/D$, even the direction-optimal two-group representation fails both criteria, with $\sigma_2=4.14^\circ$ and $\hat\rho_2=0.0645$. The normal to the corresponding exponent subspace, $\vect\phi_3\approx(0.06,0.11,0.99)^{\mathsf T}$, is nearly aligned with the $\ln(L/D)$ axis, indicating that the discarded direction is predominantly associated with tube length. Since the minimum estimated angular spread exceeds the prescribed tolerance, all three original dimensionless groups are retained, giving $k_{\mathrm{eff}}=3$.

\begin{figure}[!htbp]
    \centering
    \includegraphics[width=130mm]{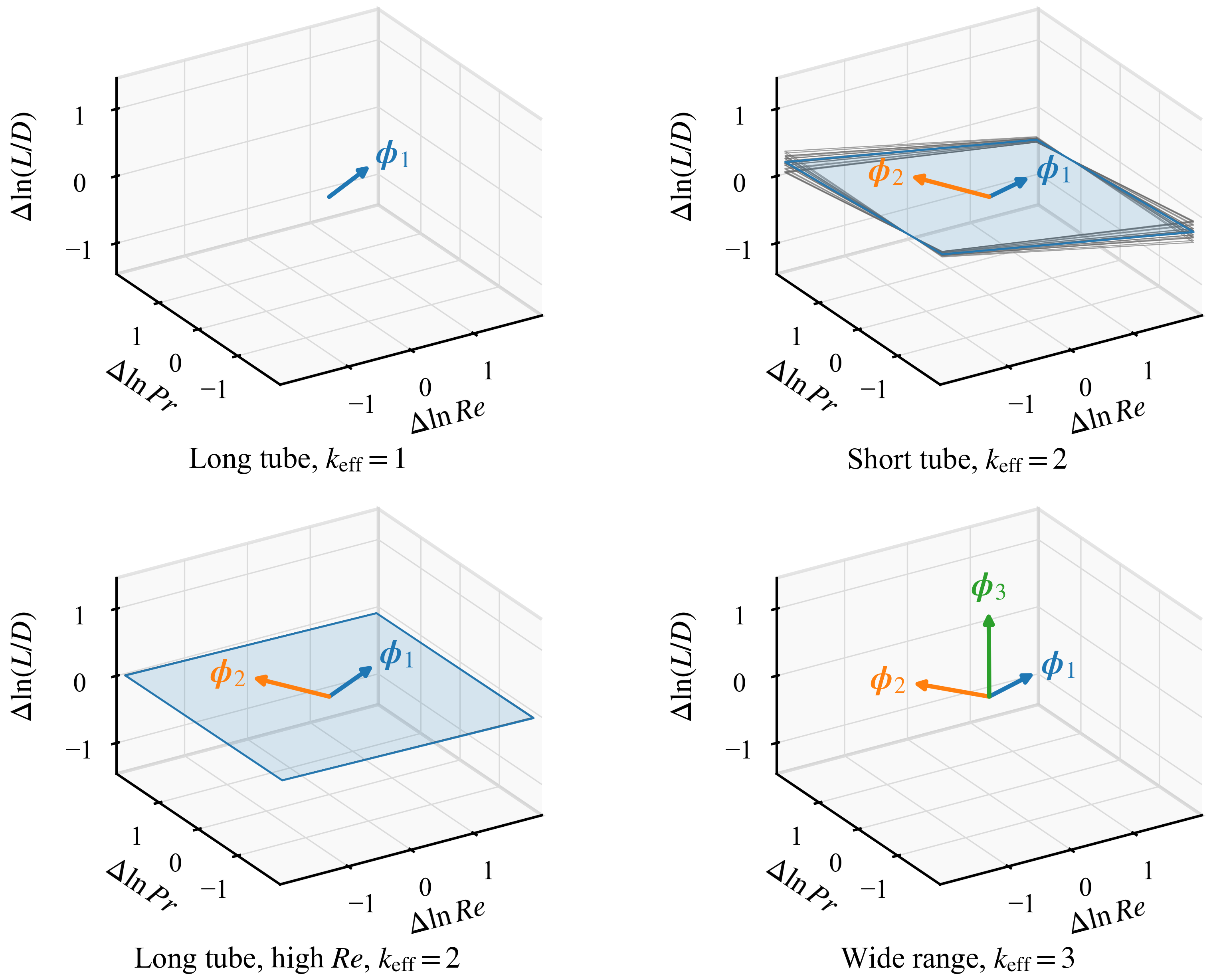}
    \caption{Identified eigenspaces in the four Gnielinski regimes. Arrows denote the leading eigenvectors, shaded regions indicate the identified two-dimensional subspaces, and gray outlines show 20 bootstrap realizations.}
    \label{fig:gn_subspaces}
\end{figure}

Although two dimensionless groups are retained in both the short-tube and high-$Re$ long-tube regimes, their exponent subspaces may not be equally well determined from finite samples. Figure~\ref{fig:gn_subspaces} compares the orientations and sampling variability of these two subspaces. In the short-tube regime, $\lambda_2=4.40\times10^{-3}$ and $\lambda_3=2.88\times10^{-3}$, giving an eigenvalue gap of $1.5\times10^{-3}$, which agrees with the quadrature reference value of $1.57\times10^{-3}$. To quantify the sampling variability of the identified exponent subspace, we use the largest principal angle between the sample and bootstrap subspaces~\citep{bjorck1973angles}, which is independent of the choice of basis within either subspace. Its 95th percentile is $\theta_{95}=5.45^\circ$. Unlike $\sigma_p$, which measures the departure of local scaling directions from a given exponent subspace, $\theta_{95}$ characterizes the sampling variability of the subspace itself.

To examine how sampling variability affects the identified exponents, we express the two retained groups in the short-tube regime using an alternative basis, $Re\,(L/D)^\alpha$ and $Pr\,(L/D)^\beta$. The bootstrap interval for $\beta$, $[-0.142,0.029]$, includes zero, leaving its sign uncertain even though the logarithmic sensitivity of $Nu$ to $L/D$ remains negative throughout the domain. By comparison, the high-$Re$ long-tube regime has a larger eigenvalue gap of $7.3\times10^{-3}$ and a much smaller $\theta_{95}$ of $0.18^\circ$, indicating a more stable exponent subspace.

\begin{figure}[!htbp]
    \centering
    \includegraphics[width=140mm]{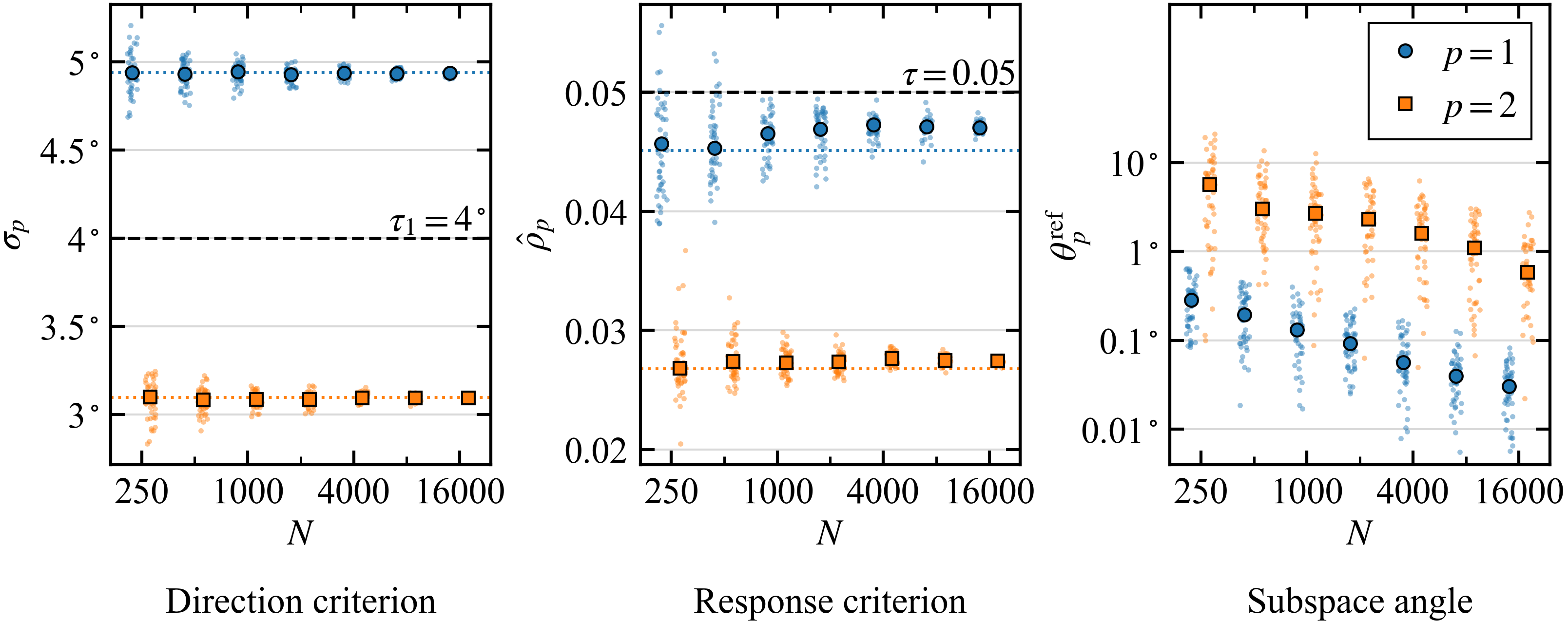}
    \caption{Short-tube convergence with sample size. From left to right, the panels show the angular spread $\sigma_p$, fitted residual $\hat\rho_p$ and principal angle $\theta_p^{\mathrm{ref}}$ to the reference subspace. Small dots show 50 independent samples at each $N$. Large circles and squares show the medians for $p=1$ and $p=2$, respectively. Dashed lines mark the tolerances and dotted lines the quadrature references.}
    \label{fig:gn_convergence}
\end{figure}

The influence of sample size on the identification of effective dimensionless groups is investigated through 50 independent sampling trials at each sample size from $N=250$ to $16\,000$ in the short-tube regime. All samples yield $k_{\mathrm{eff}}=2$ (Fig.~\ref{fig:gn_convergence}), while $\sigma_p$ and $\hat\rho_p$ approach their large-sample values as $N$ increases. Let $\theta_p^{\mathrm{ref}}$ denote the angular discrepancy between the sampled and quadrature reference exponent subspaces of dimension $p$, measured by their largest principal angle. As $N$ increases, the median of $\theta_2^{\mathrm{ref}}$ decreases from $5.6^\circ$ to $0.58^\circ$, indicating convergence toward the reference exponent subspace. Throughout this range of sample sizes, the median of $\theta_2^{\mathrm{ref}}$ remains approximately twenty times the median of $\theta_1^{\mathrm{ref}}$, indicating that the two-dimensional exponent subspace is more difficult to estimate accurately than the leading exponent direction. These results show that a stable group count can be obtained even when the orientation of the corresponding exponent subspace remains subject to appreciable sampling uncertainty.

The observed difference in sampling stability can be explained by matrix perturbation theory. For the perturbation $\Delta T=T-T^{\mathrm{ref}}$, Weyl's inequality bounds the deviation of each eigenvalue by the spectral norm $\|\Delta T\|_2$~\citep{weyl1912asymptotische}. Consequently, the sum of the discarded eigenvalues, which determines the directional criterion, is bounded in its variation independently of the eigenvalue gap. In contrast, the Davis--Kahan theorem~\citep{davis1970rotation} gives an eigenspace perturbation bound that scales as $\|\Delta T\|_2/(\lambda_p^{\mathrm{ref}}-\lambda_{p+1}^{\mathrm{ref}})$ for sufficiently small perturbations relative to the reference eigenvalue gap. A small eigenvalue gap can therefore make the orientation of the retained exponent subspace sensitive to sampling perturbations even when the eigenvalues remain relatively stable. This explains why the directional criterion and the orientation of the identified exponent subspace can exhibit different sampling sensitivities.

The explicit form of the Gnielinski correlation allows the theoretical quantities underlying both criteria to be evaluated independently of random sampling. Gauss--Legendre quadrature is applied to the outer products of the normalized analytic gradients to obtain the reference direction tensor, its eigenspaces, and the corresponding angular spreads. For the response criterion, we evaluate the minimum reconstruction error on each reference exponent subspace without restricting the response function to a particular fitting family. Since the optimal mean-square prediction is the conditional mean of $Nu$ at fixed retained coordinates, the reference response error is given by
\begin{equation}
    \rho_p^\infty=\left(\frac{E_\Omega\left[\operatorname{Var}\left(Nu\mid (V_p^{\mathrm{ref}})^{\mathsf T}\vect x\right)\right]}{\operatorname{Var}_\Omega(Nu)}\right)^{1/2}.
\end{equation}
For $p=1$ and $p=2$, the conditional moments are evaluated over planar slices and line segments of the original input domain, respectively. The resulting $\rho_p^\infty$ quantifies the irreducible response error associated with projection onto the reference exponent subspace. Increasing the quadrature order from 64 to 128 nodes per variable leaves the reference angular spreads unchanged to the reported precision and the reference response errors unchanged to five significant digits.

\begin{figure}[!htbp]
    \centering
    \includegraphics[width=140mm]{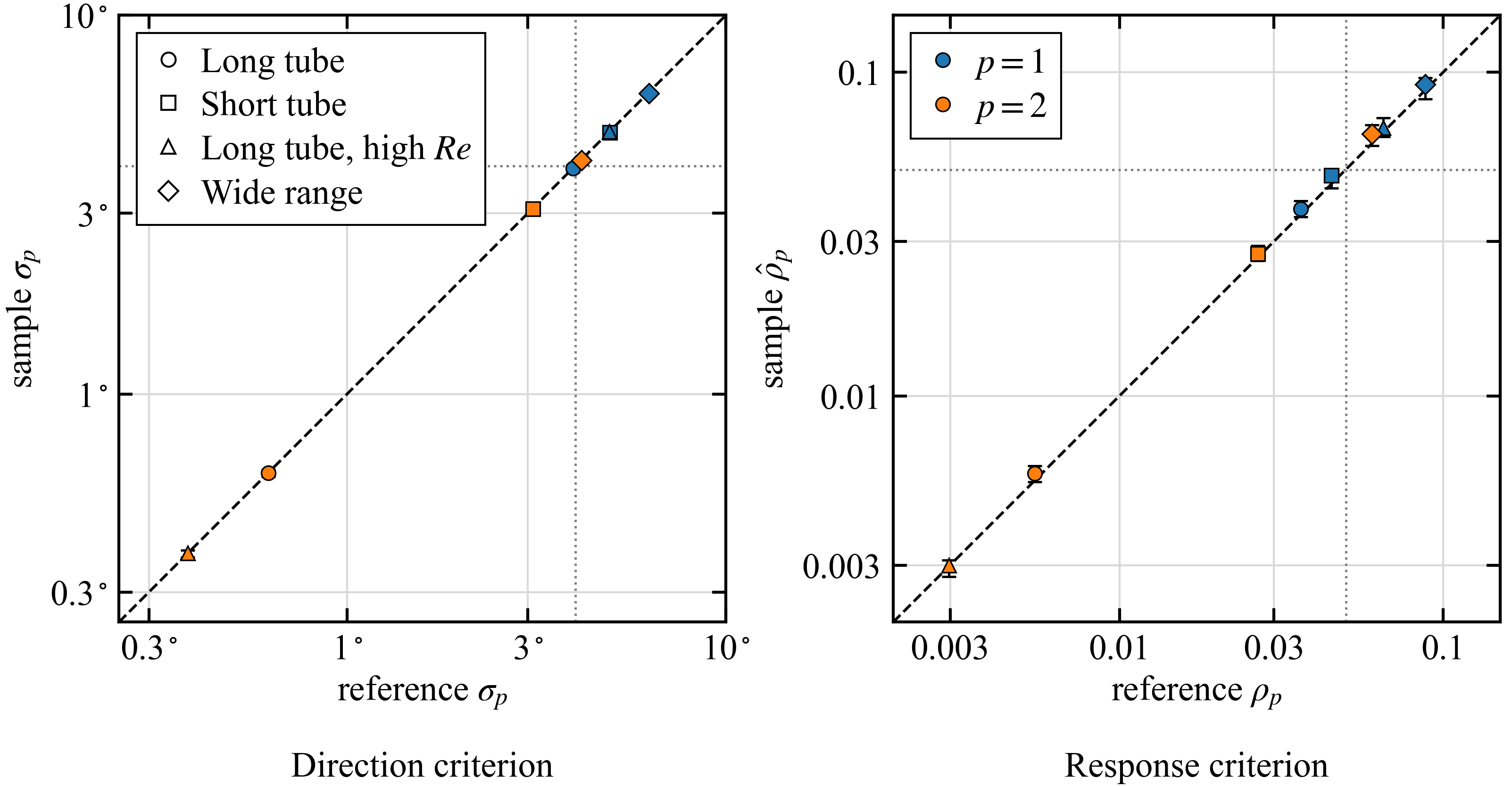}
    \caption{Sample estimates and quadrature references for the four tube heat-transfer regimes. The left panel shows the angular spread $\sigma_p$. The right panel compares the fitted residual $\hat\rho_p$ with the unrestricted reference $\rho_p^\infty$. Blue and orange markers denote $p=1$ and $p=2$, respectively. Error bars give $95\%$ bootstrap intervals. Dashed lines indicate equality and dotted lines the tolerances.}
    \label{fig:gn_reference}
\end{figure}

Figure~\ref{fig:gn_reference} compares the sample estimates of both criteria with their quadrature references. All eight reference angular spreads lie within their corresponding bootstrap intervals. To isolate the effect of polynomial approximation, we compute a reference reconstruction error $\rho_p^{\mathrm{poly}}$ on the same exponent subspace as $\rho_p^\infty$. Polynomial coefficients are determined by weighted least squares, and the normalized reconstruction error is evaluated using the same tensor-product Gauss--Legendre quadrature with 40 nodes per input coordinate. The candidate degrees and the $5\%$ stopping rule in Section~\ref{sec:estimation} are applied to the quadrature-based error without a degrees-of-freedom correction. Increasing the number of nodes per coordinate to 56 and 64 leaves $\rho_p^{\mathrm{poly}}$ unchanged to the reported precision. At the selected polynomial degrees (three or five), $\rho_p^{\mathrm{poly}}$ exceeds $\rho_p^\infty$ by $0.5\%$ to $4.8\%$, whereas $\hat\rho_p$ exceeds $\rho_p^\infty$ by $0.9\%$ to $7.1\%$. Both reference errors lie within the bootstrap intervals for $\hat\rho_p$ in all eight comparisons. These results indicate that polynomial approximation introduces only a small increase in reconstruction error and that the finite-sample estimates remain close to the quadrature references.

To assess whether the discrepancies in the estimated criteria affect the selection of effective dimensionless groups, we consider a range of directional and response tolerances, with $\tau_1\in\{2,3,4,5,6,8\}^\circ$ and $\tau\in\{0.02,0.05,0.10\}$. Across all 72 combinations of parameter regimes and tolerances, the sample-based calculations and quadrature references yield identical effective group counts. These results demonstrate that the accuracy of the estimated criteria is sufficient to reproduce the reference group-count decisions over the range of tolerances considered.

\emph{Comparison with active subspaces.}

We compare the proposed normalized-gradient construction with conventional active subspaces~\citep{constantine2017data} in the short-tube and wide-range regimes. In each regime, 50 independent samples of $N=2000$ points are drawn uniformly in logarithmic input coordinates. For each sample, the three sets of exponent subspaces are constructed from the same response evaluations and finite-difference gradients. The two active-subspace constructions use $\nabla_{\vect x}Nu$ and $\nabla_{\vect x}\ln Nu$, respectively, with the latter obtained from $\nabla_{\vect x}\ln Nu=Nu^{-1}\nabla_{\vect x}Nu$. To ensure a consistent comparison, $Nu$ is fitted on each identified subspace using the same polynomial family and degree-selection rule described in Section~\ref{sec:estimation}.

Table~\ref{tab:gn_active_comparison} summarizes the distributions of the angular spread $\sigma(V)$ and the normalized reconstruction error $e_{\mathrm{rec}}(V)$, together with the numbers of trials satisfying each criterion and both criteria. Both quantities are evaluated for each identified exponent subspace with an orthonormal basis $V$ over the input domain by Gauss--Legendre quadrature with 24 nodes per input coordinate. The angular spread $\sigma(V)$ is evaluated using Eq.~\eqref{eq:sigma} with $D_{\min}(p)$ replaced by $D(V)=1-\operatorname{tr}(V^{\mathsf T}TV)$, where $T$ is evaluated by the same quadrature. This extension yields a finite real value for $D(V)<(d-p)/d$, where $(d-p)/d$ is the directional departure associated with second-order isotropy. This inequality holds for all subspaces considered in the comparison. The normalized reconstruction error of the fitted polynomial $\hat g_V$ is defined as
\begin{equation}
    e_{\mathrm{rec}}(V)=\left(\frac{E_\Omega\left[\left(Nu-\hat g_V(V^{\mathsf T}\vect x)\right)^2\right]}{\operatorname{Var}_\Omega(Nu)}\right)^{1/2}.
\end{equation}
Evaluating both quantities independently of the training samples provides a common basis for comparing the directional and reconstruction accuracy of the three subspace constructions.

\begin{table}[!htbp]
    \centering
    \small
    \setlength{\tabcolsep}{4pt}
    \renewcommand{\arraystretch}{1.2}
    \caption{Comparison of normalized gradients and active subspaces (AS) over 50 independent samples ($N=2000$). Errors are evaluated by independent quadrature and reported as medians with 2.5th--97.5th percentile ranges. The last three columns count trials satisfying the directional tolerance ($4^\circ$), the response tolerance ($0.05$), and both.}
    \label{tab:gn_active_comparison}
    \begin{tabular*}{\linewidth}{@{\extracolsep{\fill}}lclccccc@{}}
        \toprule
        & & & & & \multicolumn{3}{c}{Trials passed} \\
        \cmidrule(lr){6-8}
        Regime & $p$ & Method & $\sigma(V)$ ($^\circ$) & $e_{\mathrm{rec}}(V)$ & Direction & Response & Both \\
        \midrule
        Short tube & 1 & Normalized     & $4.939$ $[4.938,4.942]$ & $0.0472$ $[0.0450,0.0480]$ & 0  & 50 & 0  \\
                   &   & AS on $Nu$     & $5.222$ $[5.176,5.303]$ & $0.0508$ $[0.0488,0.0528]$ & 0  & 7  & 0  \\
                   &   & AS on $\ln Nu$ & $4.939$ $[4.938,4.944]$ & $0.0475$ $[0.0452,0.0484]$ & 0  & 50 & 0  \\
        \addlinespace[3pt]
                   & 2 & Normalized     & $3.099$ $[3.097,3.107]$ & $0.0279$ $[0.0275,0.0288]$ & 50 & 50 & 50 \\
                   &   & AS on $Nu$     & $3.437$ $[3.114,4.202]$ & $0.0369$ $[0.0295,0.0438]$ & 43 & 50 & 43 \\
                   &   & AS on $\ln Nu$ & $3.099$ $[3.097,3.107]$ & $0.0280$ $[0.0275,0.0291]$ & 50 & 50 & 50 \\
        \midrule
        Wide range & 1 & Normalized     & $6.262$ $[6.261,6.265]$ & $0.0910$ $[0.0868,0.0954]$ & 0  & 0  & 0  \\
                   &   & AS on $Nu$     & $7.202$ $[7.129,7.312]$ & $0.0943$ $[0.0900,0.0983]$ & 0  & 0  & 0  \\
                   &   & AS on $\ln Nu$ & $6.262$ $[6.261,6.268]$ & $0.0924$ $[0.0869,0.0955]$ & 0  & 0  & 0  \\
        \addlinespace[3pt]
                   & 2 & Normalized     & $4.156$ $[4.151,4.174]$ & $0.0635$ $[0.0625,0.0665]$ & 0  & 0  & 0  \\
                   &   & AS on $Nu$     & $5.782$ $[5.715,5.857]$ & $0.0497$ $[0.0485,0.0513]$ & 0  & 36 & 0  \\
                   &   & AS on $\ln Nu$ & $4.155$ $[4.151,4.175]$ & $0.0636$ $[0.0626,0.0665]$ & 0  & 0  & 0  \\
        \bottomrule
    \end{tabular*}
\end{table}

In the short-tube regime, the one-group representations obtained using normalized gradients satisfy the response tolerance in all 50 trials but fail the directional criterion in every trial. With two groups, both tolerances are satisfied in all 50 trials using normalized gradients and active subspaces on $\ln Nu$, compared with 43 trials using active subspaces on $Nu$. A different trade-off is observed in the wide-range regime, where the two-group representations constructed using active subspaces on $Nu$ satisfy the response tolerance in 36 of the 50 trials. However, the reference minimum angular spread obtained by numerical quadrature is $\sigma_2^{\mathrm{ref}}=4.151^\circ$, exceeding the prescribed directional tolerance of $4^\circ$. Thus, within the numerical accuracy of the quadrature, no two-dimensional exponent subspace can satisfy the directional criterion in this regime, irrespective of its reconstruction accuracy. Active subspaces on $\ln Nu$ yield nearly identical median angular spreads and reconstruction errors to those obtained using normalized gradients in both regimes. These comparisons highlight the complementary roles of directional agreement and response accuracy in assessing reduced dimensionless representations.

\subsection{Sphere drag in continuum and rarefied flow}
\label{sec:henderson}

The dominant dimensionless dependencies of sphere drag differ between continuum and free-molecular flow regimes. In the continuum regime considered here, the drag coefficient depends predominantly on the Reynolds and Mach numbers, with weak temperature dependence. In contrast, the free-molecular limit of the Henderson correlation depends on the molecular speed ratio and the sphere-to-gas temperature ratio. These contrasting dependencies allow us to examine whether the proposed method can recover different physical combinations of the dimensionless inputs even when the effective group count is the same. We use four logarithmic input coordinates, $\vect x=(\ln Re,\ln M,\ln(T_w/T),\ln\gamma)$, where $Re$ and $M$ are based on the relative velocity, $T_w/T$ is the ratio of the sphere surface temperature to the free-stream gas temperature, and $\gamma$ is the ratio of specific heats. Rather than prescribing the molecular speed ratio $S=M\sqrt{\gamma/2}$ as an input, we treat $M$ and $\gamma$ separately so that their exponent relation must be identified by the method.

For subsonic flow ($M<1$), the Henderson correlation~\citep{henderson1976drag} gives the drag coefficient
\begin{equation}
    \begin{aligned}
        C_D ={}& 24\left[Re + S\left\{4.33 + \frac{3.65-1.53\,T_w/T}{1+0.353\,T_w/T}\exp\!\left(-0.247\,\frac{Re}{S}\right)\right\}\right]^{-1}\\
        &+ \exp\!\left(-\frac{0.5\,M}{\sqrt{Re}}\right)\left[\frac{4.5+0.38\,(0.03\,Re+0.48\sqrt{Re})}{1+0.03\,Re+0.48\sqrt{Re}} + 0.1\,M^2 + 0.2\,M^8\right]\\
        &+ \left[1-\exp\!\left(-\frac{M}{Re}\right)\right]0.6\,S.
    \end{aligned}
    \label{eq:henderson}
\end{equation}
The temperature dependence appears only in the first term and is suppressed by the exponential factor $\exp(-0.247\,Re/S)$ as $Re/S$ increases. The dependence on $\gamma$ enters entirely through $S$, whereas $M$ also appears independently through $M/Re$, $M/\sqrt{Re}$, and the compressibility terms $0.1M^2+0.2M^8$. Consequently, the extent to which the effects of $M$ and $\gamma$ can be combined into the molecular speed ratio depends on the relative importance of these separate Mach-number contributions.

\begin{figure}[!htbp]
    \centering
    \includegraphics[width=140mm]{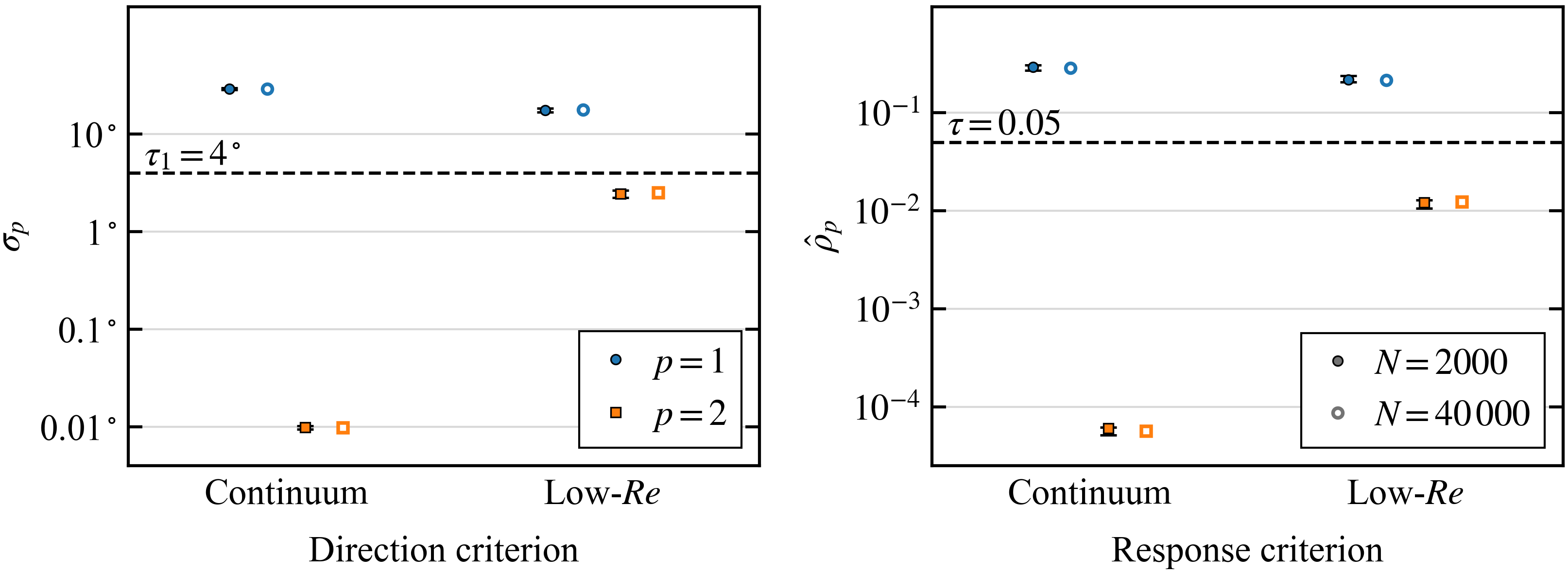}
    \caption{Angular spread $\sigma_p$ (left) and fitted residual $\hat\rho_p$ (right) for the two sphere-drag regimes. Circles and squares denote $p=1$ and $p=2$, respectively. Filled and open markers denote $N=2000$ and $N=40\,000$. Error bars indicate 95\% bootstrap intervals, and dashed lines denote the prescribed tolerances.}
    \label{fig:hd_criteria}
\end{figure}

\emph{Effective dimensionless groups in the continuum and low-$Re$ regimes.}
The two parameter domains listed in Table~\ref{tab:hd_windows} have identical ranges of $T_w/T$ and $\gamma$ but differ primarily in their Reynolds number ranges. Sampling consistency is assessed by increasing the sample size from $N=2000$ to $N=40\,000$. For both $p=1$ and $p=2$, the angular spreads and fitted residuals obtained with the larger sample lie within the corresponding bootstrap intervals obtained with $N=2000$. Both sample sizes yield $k_{\mathrm{eff}}=2$ in each regime (Fig.~\ref{fig:hd_criteria}), indicating that the group-count decisions are insensitive to the increase in sample size. The reduction decisions are further examined for $\tau_1\in\{2,3,4,5,6,8\}^\circ$ and $\tau\in\{0.02,0.05,0.10\}$. Although the two regimes have the same effective group count at the nominal tolerances, their underlying scaling structures differ, as revealed by the eigenvalue spectra and group exponents in Tables~\ref{tab:hd_eigenvalues} and~\ref{tab:hd_groups}.

\begin{table}[!htbp]
    \centering
    \caption{Parameter ranges for the two sphere-drag regimes.}
    \label{tab:hd_windows}
    \begin{tabular}{lcccc}
        \toprule
        Regime & $Re$ & $M$ & $T_w/T$ & $\gamma$ \\
        \midrule
        Continuum & $200$--$10^4$ & $0.15$--$0.95$ & $1$--$4$ & $1.1$--$1.67$ \\
        Low-$Re$ & $1$--$100$ & $0.1$--$0.9$ & $1$--$4$ & $1.1$--$1.67$ \\
        \bottomrule
    \end{tabular}
\end{table}

In the continuum regime, the exponential factor $\exp(-0.247\,Re/S)$ suppresses the temperature dependence to such an extent that the finite-difference sensitivity to $T_w/T$ is numerically zero in double precision. The RMS logarithmic sensitivity to $\gamma$ is $9.5\times10^{-5}$, several orders of magnitude smaller than those to $Re$ and $M$, which are $0.197$ and $0.390$, respectively. These weak dependencies on $T_w/T$ and $\gamma$ are consistent with the identified two-dimensional exponent subspace lying almost exactly in the $(\ln Re,\ln M)$ coordinate plane.

The one-group representation fails both criteria, with $\sigma_1=29.1^\circ$ and $\hat\rho_1=0.292$. Retaining two groups reduces these values to $0.010^\circ$ and $6.0\times10^{-5}$, respectively, yielding $k_{\mathrm{eff}}=2$ for all tested tolerances. The third eigenvalue is $2.97\times10^{-8}$ and the fourth is numerically zero, indicating that the local sensitivity directions are almost entirely confined to a two-dimensional exponent subspace. The largest principal angle between the identified subspace and the $(\ln Re,\ln M)$ coordinate plane is $\theta_{\mathrm C}=0.0165^\circ$, with a bootstrap interval of $[0.0157^\circ,0.0173^\circ]$. Using the exponents reported in Table~\ref{tab:hd_groups} for the basis normalized on $Re$ and $M$, the retained groups can be written as $\hat\Pi_1=Re\,\gamma^{3.8\times10^{-5}}$ and $\hat\Pi_2=M\,\gamma^{2.9\times10^{-4}}$. The negligible magnitudes of the $\gamma$ exponents confirm that the identified reduction closely recovers the dominant dependence of continuum sphere drag on $Re$ and $M$.

\begin{table}[!htbp]
    \centering
    \small
    \setlength{\tabcolsep}{5pt}
    \renewcommand{\arraystretch}{1.2}
    \caption{Direction-tensor eigenvalues for the two sphere-drag regimes at $N=2000$ and $N=40\,000$.}
    \label{tab:hd_eigenvalues}
    \begin{tabular*}{\linewidth}{@{\extracolsep{\fill}}llcccc@{}}
        \toprule
        Regime & $N$ & $\lambda_1$ & $\lambda_2$ & $\lambda_3$ & $\lambda_4$ \\
        \midrule
        Continuum & $2000$ & $0.7821$ & $0.2179$ & $2.97\times10^{-8}$ & $0$ \\
        & $40\,000$ & $0.7834$ & $0.2166$ & $2.96\times10^{-8}$ & $0$ \\
        \addlinespace[4pt]
        Low-$Re$ & $2000$ & $0.9112$ & $0.0870$ & $1.42\times10^{-3}$ & $4.01\times10^{-4}$ \\
        & $40\,000$ & $0.9106$ & $0.0875$ & $1.51\times10^{-3}$ & $4.12\times10^{-4}$ \\
        \bottomrule
    \end{tabular*}
\end{table}

\begin{table}[!htbp]
    \centering
    \small
    \renewcommand{\arraystretch}{1.2}
    \caption{Identified eigenspaces and dimensionless groups in the two sphere-drag regimes. $\theta_{95}$ denotes the 95th percentile of the largest bootstrap principal angle.}
    \label{tab:hd_groups}

    \begin{tabular*}{\linewidth}{@{\extracolsep{\fill}}lclcc@{}}
        \toprule
        Regime & Direction & Components
        & $\lambda_2-\lambda_3$ & $\theta_{95}$ \\
        \midrule
        Continuum & $\vect\phi_1$ & $(0.866,-0.500,0,0)$ & $0.218$ & $0.001^\circ$ \\
        & $\vect\phi_2$ & $(0.500,0.866,0,0)$ & & \\
        \addlinespace[4pt]
        Low-$Re$ & $\vect\phi_1$ & $(0.982,0.168,-0.012,0.085)$ & $0.0856$ & $0.68^\circ$ \\
        & $\vect\phi_2$ & $(-0.188,0.905,-0.110,0.366)$ & & \\
        \bottomrule
    \end{tabular*}

    \vspace{8pt}

    \begin{tabular*}{\linewidth}{@{\extracolsep{\fill}}llcccc@{}}
        \toprule
        Regime & Group & $a$ & 95\% CI of $a$ & $b$ & 95\% CI of $b$ \\
        \midrule
        Continuum & $\hat\Pi_1$ ($Re$) & $0$ & --- & $3.8\times10^{-5}$ & $[2.6,5.0]\times10^{-5}$ \\
        & $\hat\Pi_2$ ($M$) & $0$ & --- & $2.9\times10^{-4}$ & $[2.7,3.0]\times10^{-4}$ \\
        \addlinespace[4pt]
        Low-$Re$ & $\hat\Pi_1$ ($Re$) & $0.008$ & $[0.007,0.010]$ & $0.017$ & $[0.014,0.020]$ \\
        & $\hat\Pi_2$ ($M$) & $-0.119$ & $[-0.128,-0.110]$ & $0.408$ & $[0.397,0.419]$ \\
        \bottomrule
    \end{tabular*}

    \par\smallskip
    \begin{minipage}{\linewidth}
        \footnotesize       
        Eigenvector components follow $(\ln Re,\ln M,\ln(T_w/T),\ln\gamma)$ and are rounded to three decimal places. The two groups are written as $Re(T_w/T)^a\gamma^b$ and $M(T_w/T)^a\gamma^b$, respectively. The intervals for $a$ and $b$ are $95\%$ bootstrap intervals.
    \end{minipage}
\end{table}

Unlike in the continuum regime, all four dimensionless inputs contribute to the drag coefficient in the low-$Re$ regime, with RMS logarithmic sensitivities of $0.559$, $0.189$, $0.026$, and $0.085$ for $Re$, $M$, $T_w/T$, and $\gamma$, respectively. Despite the large leading eigenvalue of $\lambda_1=0.9112$, the one-group representation fails both criteria, with $\sigma_1=17.61^\circ$ and $\hat\rho_1=0.218$. Retaining two groups gives $\sigma_2=2.45^\circ$ and $\hat\rho_2=0.0121$, satisfying both criteria at the nominal tolerances. The eigenvalue gap of $0.0856$ and the small bootstrap angle $\theta_{95}=0.68^\circ$ indicate that the identified exponent subspace is relatively stable under resampling. Unlike the continuum reduction, the two retained groups combine all four original dimensionless inputs rather than simply neglecting the weakly influential inputs. The effective group count remains two for all tested tolerance combinations except those with $\tau_1=2^\circ$, for which three groups are selected irrespective of the response tolerance.

Using the exponents reported in Table~\ref{tab:hd_groups}, the second retained group in the low-$Re$ regime can be written as $\hat\Pi_2=M(T_w/T)^{-0.119}\gamma^{0.408}$. The bootstrap interval of $[0.397,0.419]$ for the $\gamma$ exponent lies below the exponent of $1/2$ in the molecular speed ratio. In terms of $S$, the identified group can equivalently be expressed, up to a constant factor, as $\hat\Pi_2\propto S^{0.816}M^{0.184}(T_w/T)^{-0.119}$, indicating additional Mach-number and temperature dependence beyond that represented by $S$. Replacing $\gamma$ with $S$ in the original input coordinates gives an RMS logarithmic sensitivity to $S$ of $0.170$ at fixed $(Re,M,T_w/T)$, twice the original sensitivity to $\gamma$. Meanwhile, the RMS logarithmic sensitivity to $M$ decreases from $0.189$ at fixed $\gamma$ to $0.052$ at fixed $S$. These results indicate that the molecular speed ratio captures a substantial part of the Mach-number dependence, while an independent Mach-number dependence remains in the low-$Re$ regime.

For comparison, we construct a physically motivated exponent subspace spanned by the exponent vectors of $Re$ and $S$. The largest principal angle between this subspace and $\mathcal S_2$ is $7.71^\circ$. Despite their different orientations, both subspaces satisfy the prescribed tolerances, with an angular spread of $3.40^\circ$ and a fitted residual of $0.025$ for the physically motivated subspace. The smaller values obtained on $\mathcal S_2$ are consistent with its retention of additional Mach-number and temperature dependence. This comparison demonstrates that the uniqueness of the direction-optimal subspace does not imply the uniqueness of the subspaces satisfying both criteria. Such non-uniqueness is distinct from the freedom to choose different bases within the same subspace and from the sampling uncertainty in the estimated subspace orientation.

\begin{figure}[!htbp]
    \centering
    \includegraphics[width=140mm]{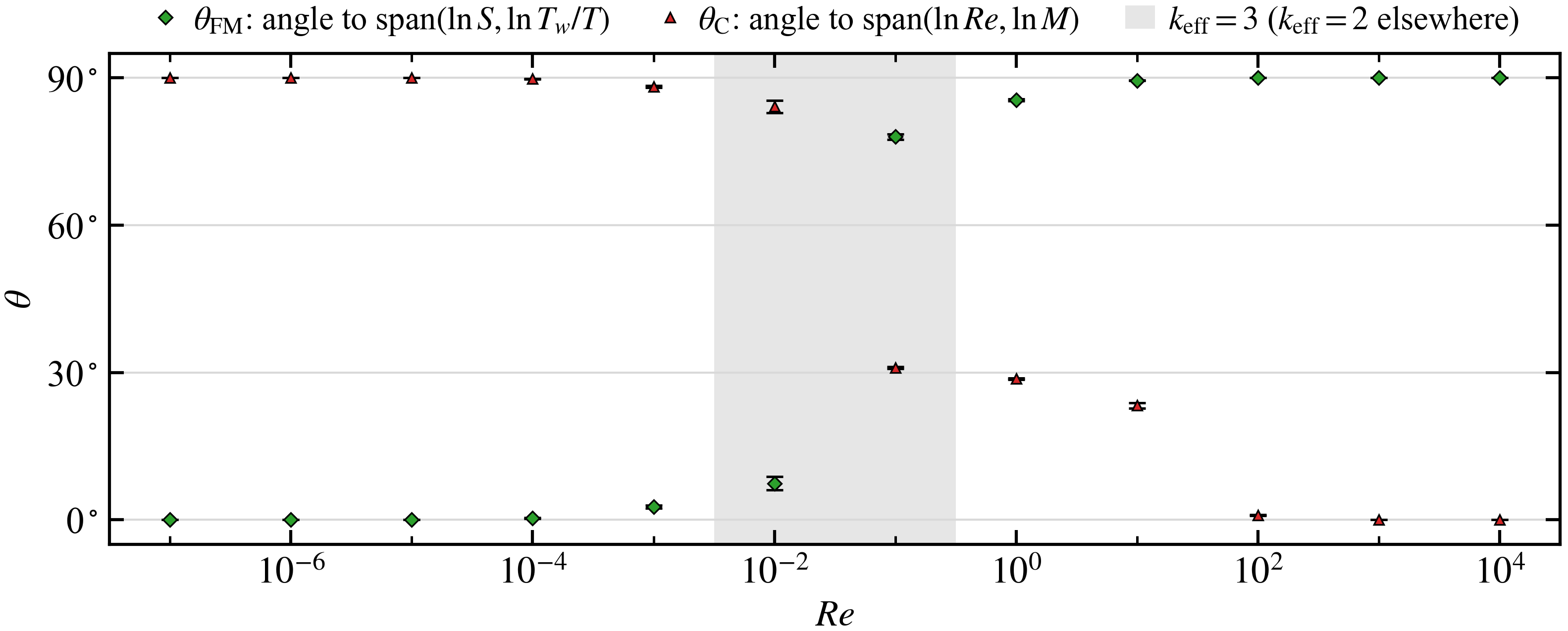}
    \caption{Largest principal angles between $\mathcal S_2$ and the free-molecular and continuum reference subspaces across the Reynolds-number windows. Each point is plotted at the geometric mean of the window endpoints. Error bars denote 95\% bootstrap intervals, and shaded regions indicate $k_{\mathrm{eff}}=3$.}
    \label{fig:hd_regimes}
\end{figure}

\emph{Evolution of scaling structures across Reynolds-number windows.}
The evolution of the identified exponent subspace is examined across twelve overlapping Reynolds-number windows, $Re\in[10^a,10^{a+2}]$, where $a=-8,\ldots,3$. Each window contains $N=2000$ sample points, with the ranges of the other dimensionless inputs fixed at their low-$Re$ values. The direction-optimal two-dimensional exponent subspace $\mathcal S_2$ is tracked across all windows, including those in which three effective groups are selected. The limiting dependencies of the Henderson correlation provide two physically motivated reference subspaces. Defining $r=T_w/T$ and $g(r)=4.33+(3.65-1.53r)/(1+0.353r)$, the free-molecular limit at fixed $M>0$, $r$, and $\gamma$ is
\begin{equation}
    \lim_{Re\to0}C_D=\frac{24}{Sg(r)}+0.6S.
\end{equation}
The drag coefficient in this limit depends only on $S$ and $T_w/T$. In contrast, at high $Re$, the temperature dependence is exponentially suppressed and the influence of $\gamma$ diminishes, leaving $Re$ and $M$ as the dominant inputs over the continuum ranges considered. Figure~\ref{fig:hd_regimes} reports the largest principal angles $\theta_{\mathrm{FM}}$ and $\theta_{\mathrm C}$ between $\mathcal S_2$ and the reference exponent subspaces associated with $(S,T_w/T)$ and $(Re,M)$, respectively. These angles measure how closely the identified exponent subspace aligns with the known scaling structures of the free-molecular and continuum regimes as the Reynolds-number window changes.

The three lowest Reynolds-number windows ($Re\leq10^{-4}$) all yield $k_{\mathrm{eff}}=2$, with $\sigma_2\leq0.004^\circ$ and $\theta_{\mathrm{FM}}\leq0.007^\circ$. The one-group representations satisfy the response criterion, with $\hat\rho_1$ ranging from $0.030$ to $0.032$, but their angular spreads of $4.23^\circ$--$4.33^\circ$ exceed the directional tolerance. Retaining a second group accommodates the variation in the relative sensitivities to $S$ and $T_w/T$ that cannot be adequately represented by a single exponent direction. The nearly zero values of $\theta_{\mathrm{FM}}$ indicate that the identified exponent subspaces closely recover the scaling structure of the free-molecular limit.

The lowest Reynolds-number window, $Re\in[10^{-8},10^{-6}]$, illustrates how physically interpretable dimensionless groups can be recovered from the identified exponent subspace. In the original input coordinates, an exponent vector $\vect v$ represents the group
\begin{equation}
    \Pi(\vect v)=Re^{v_1}M^{v_2}(T_w/T)^{v_3}\gamma^{v_4}.
    \label{eq:hd_group}
\end{equation}
Rescaling each of the two leading eigenvectors so that its largest-magnitude component equals one gives
\begin{equation}
    \vect q_1\simeq(0,\;1,\;-0.4188,\;0.5000)^{\mathsf T},
    \qquad
    \vect q_2\simeq(0,\;0.3350,\;1,\;0.1675)^{\mathsf T}.
    \label{eq:hd_eigvec}
\end{equation}
Both exponent vectors combine the Mach number, temperature ratio, and specific heat ratio. To separate the Mach-number and temperature-ratio coordinates, we construct an alternative basis of the same exponent subspace. Let $Q=[\vect q_1\;\vect q_2]$ and let $Q_{MT}$ denote the submatrix formed by the rows corresponding to $M$ and $T_w/T$. Multiplication by $Q_{MT}^{-1}$ transforms these two rows into the identity matrix, yielding
\begin{equation}
    Q_{MT}=
    \begin{pmatrix}
        1&0.3350\\
        -0.4188&1
    \end{pmatrix},
    \qquad
    \widetilde Q=QQ_{MT}^{-1}\simeq
    \begin{pmatrix}
        0&0\\
        1&0\\
        0&1\\
        0.5000&0
    \end{pmatrix}.
    \label{eq:hd_pivot}
\end{equation}
The columns of $\widetilde Q$ correspond to groups approximately equal to $M\gamma^{0.5000}=\sqrt{2}S$ and $T_w/T$, recovering the dimensionless combinations of the free-molecular drag law. Across the three lowest Reynolds-number windows, the groups expressed in this basis take the forms $M\gamma^{\beta_1}Re^{c_1}$ and $(T_w/T)\gamma^{\beta_2}Re^{c_2}$. The exponent $\beta_1$ remains close to $0.5$ ($0.49998$ in the third window), while $|c_1|$, $|c_2|$, and $|\beta_2|$ are all below $1.2\times10^{-4}$.

The recovery of the free-molecular scaling structure can also be verified independently of the choice of basis. Across the three lowest Reynolds-number windows, every unit exponent vector $\vect v\in\operatorname{col}(V_2)$ satisfies $|v_1|<1.2\times10^{-4}$ and $|v_4-v_2/2|<3\times10^{-5}$. The first inequality indicates that the Reynolds-number exponent is negligible throughout the identified subspace, while the second shows that the $\gamma$ exponent is approximately half the Mach-number exponent, consistent with $S=M\sqrt{\gamma/2}$. These results establish that the recovered scaling relation is a property of the entire exponent subspace rather than of a particular choice of basis.

As the Reynolds-number windows move toward the continuum regime, $\theta_{\mathrm{FM}}$ increases from nearly $0^\circ$ toward $90^\circ$, while $\theta_{\mathrm C}$ decreases from nearly $90^\circ$ toward zero. In the two highest Reynolds-number windows ($Re\geq10^2$), $\theta_{\mathrm C}$ is only $0.030^\circ$ and $0.005^\circ$, respectively, with $k_{\mathrm{eff}}=2$ in both. The change in the orientation of the candidate two-dimensional exponent subspace can also be examined through its group exponents. In the basis normalized on $Re$ and $M$, the Mach-based group takes the form $M(T_w/T)^{a_2}\gamma^{b_2}$. When $a_2=0$, the values $b_2=1/2$ and $b_2=0$ correspond to groups proportional to $S$ and equal to $M$, respectively. Across the six successive windows from $[10^{-2},1]$ to $[10^3,10^5]$, $b_2$ takes the values $0.462$, $0.463$, $0.411$, $0.013$, $4\times10^{-4}$, and $7\times10^{-5}$. The overall decrease in $b_2$, together with the decreasing $\theta_{\mathrm C}$, reflects the diminishing influence of $\gamma$ as the flow approaches the continuum regime. These results illustrate how the exponent combinations associated with the direction-optimal subspaces evolve across parameter domains. An independent sample in the $Re\in[1,10^2]$ window yields $b_2=0.411$ (bootstrap interval $[0.399,0.421]$), consistent with the original low-$Re$ estimate of $0.408$ (interval $[0.397,0.419]$).

\emph{Group counts in intermediate Reynolds-number windows.}
A two-group representation remains admissible in most intermediate Reynolds-number windows. For example, over $Re\in[10^{-1},10]$, the principal angles are $\theta_{\mathrm{FM}}=85.5^\circ$ and $\theta_{\mathrm C}=28.7^\circ$, while the angular spread of $\sigma_2=3.25^\circ$ and the fitted residual both satisfy their respective tolerances. The identified scaling structure in an intermediate regime can therefore differ substantially from both limiting reference structures. More generally, the form of the effective dimensionless groups depends on the prescribed parameter domain. The existence of a two-group representation in individual windows does not imply that a common pair of groups can satisfy both criteria over their combined domain.

Two neighboring Reynolds-number windows yield $k_{\mathrm{eff}}=3$, although the two-group representations fail for different reasons. Over $Re\in[10^{-3},10^{-1}]$, the direction-optimal two-dimensional exponent subspace satisfies the directional criterion with $\sigma_2=2.08^\circ$, but the fitted residual of $\hat\rho_2=0.0575$ (bootstrap interval $[0.0502,0.0641]$) exceeds the response tolerance of $0.05$. The selection of three groups in this window is therefore driven by the reconstruction error of the polynomial fitted on the identified subspace rather than by insufficient directional agreement. This result complements the short-tube case in Section~\ref{sec:gnielinski}, where the response criterion was satisfied but the directional criterion required an additional group. Together, these cases illustrate the complementary roles of the two criteria in determining the effective group count.

In the neighboring window $Re\in[10^{-2},1]$, the angular spread of the two-group candidate is $\sigma_2=4.05^\circ$, marginally exceeding the directional tolerance. Its bootstrap interval of $[3.96^\circ,4.13^\circ]$ crosses the tolerance boundary, indicating uncertainty in whether the two-group candidate satisfies the directional criterion. Retaining three groups brings both criteria well within their respective tolerances in the two windows, with $(\sigma_3,\hat\rho_3)=(0.67^\circ,0.002)$ and $(0.78^\circ,0.004)$, respectively.

The Knudsen-number distributions in three neighboring Reynolds-number windows are compared to assess whether the selection of a third group is associated with the prevalence of transitional flow. Using $Kn=\sqrt{\gamma\pi/2}\,M/Re$, we classify $0.1<Kn<10$ as transitional flow and $Kn>10$ as free-molecular flow~\citep{gu2019nonequilibrium}. In the window $Re\in[10^{-3},10^{-1}]$, $81\%$ of the sample points lie in the free-molecular regime, with a median Knudsen number of $41$. In the neighboring window $Re\in[10^{-2},1]$, $68\%$ of the points lie in the transitional regime, with a median Knudsen number of $4.5$. Although the transitional fraction increases to $80\%$ in the next window, $Re\in[10^{-1},10]$, with a median Knudsen number of $0.41$, two groups are sufficient to satisfy both criteria. These results indicate that the effective group count cannot be inferred solely from the prevalence of transitional flow within a parameter domain.

\section{Conclusion}
\label{sec:conclusion}

We developed a framework for identifying the effective number and form of dimensionless groups within a prescribed parameter domain by imposing separate requirements on alignment with local scaling directions and the accuracy of response reconstruction. The eigendecomposition of the direction tensor constructed from normalized response gradients identifies the minimum directional departure and the corresponding direction-optimal exponent subspace for each candidate group count. The effective group count is determined as the smallest dimension along the nested sequence of direction-optimal subspaces that satisfies both criteria. For exact domain averages in fixed logarithmic input coordinates, if the minimum angular spread at a given dimension exceeds the prescribed tolerance, no exponent subspace of that dimension or lower can satisfy the directional criterion. Consequently, if the identified groups satisfy both criteria and the directional criterion rules out any reduction with fewer groups, the identified group count is guaranteed to be the minimum required to satisfy both criteria. 

The three physical systems illustrate the complementary roles of the directional and response criteria. A reduced correlation can satisfy the response tolerance while failing to capture variations in the relative sensitivities of the response to its dimensionless inputs. Conversely, satisfactory directional agreement does not necessarily ensure that the fitted correlation meets the response tolerance. The identified dimensionless groups recover known limiting dependencies and reveal how changes in the relative influence of the inputs across parameter domains can alter the form of the effective groups without necessarily changing their number.

The agreement between the sample-based calculations and independent numerical quadrature across the heat-transfer domains and tolerances examined supports the reliability of the proposed numerical procedure. The repeated sampling results further demonstrate that a stable effective group count does not necessarily imply a well-determined exponent subspace or precise estimates of the group exponents. The present numerical investigations are restricted to deterministic correlations. Future work will investigate how noise in numerical simulation and experimental data affects the estimation of local sensitivity directions and, consequently, the identification of the effective group count and the associated exponent subspace.

\section*{CRediT authorship contribution statement}

\textbf{Dingbang Yan:} Methodology, Software, Validation, Formal analysis, Investigation, Data curation, Writing -- original draft, Visualization. \textbf{Hua-Dong Yao:} Conceptualization, Methodology, Resources, Writing -- review \& editing, Supervision, Project administration, Funding acquisition.

\section*{Declaration of competing interest}

The authors declare that they have no known competing financial interests or personal relationships that could have appeared to influence the work reported in this paper.

\section*{Acknowledgements}

This study was funded by the European Commission through the Marie Sk\l{}odowska-Curie Actions Doctoral Network project ``Coupled Problems for Decarbonisation in Industry and Power Generation'' (COMBINE, Grant ID: 101227547).

\section*{Data availability}

No external datasets were used in this study. All numerical data were generated from the analytical expressions and physical correlations described in the manuscript using the specified computational procedures.

\section*{Declaration of generative AI and AI-assisted technologies in the manuscript preparation process}

During the preparation of this manuscript, the authors used ChatGPT to assist with language editing, text organization, and manuscript consistency checks. The authors reviewed and edited the resulting content and take full responsibility for the content of the publication.

\bibliographystyle{cas-model2-names}

\bibliography{
ref/bakarji2022buckingham,
ref/barenblatt1996scaling,
ref/bickel1981asymptotic,
ref/bjorck1973angles,
ref/bridgman1922dimensional,
ref/buckingham1914physically,
ref/cheng2026aibuckingham,
ref/colebrook1939turbulent,
ref/constantine2014active,
ref/constantine2017data,
ref/constantine2017ridge,
ref/curtis1982dimensional,
ref/davis1970rotation,
ref/efron1979bootstrap,
ref/efron1993introduction,
ref/fan1949theorem,
ref/fisher1987statistical,
ref/fisher1993statistical,
ref/gnielinski2010g1,
ref/gu2019nonequilibrium,
ref/henderson1976drag,
ref/hokanson2018ridge,
ref/holodnak2018probabilistic,
ref/jofre2020dimensional,
ref/jofre2023dimensionality,
ref/langhaar1951dimensional,
ref/mardia2000directional,
ref/mendez2005scaling,
ref/moody1944friction,
ref/pinkus2015ridge,
ref/rayleigh1915principle,
ref/sedov1959similarity,
ref/seshadri2019gaussian,
ref/szirtes2007applied,
ref/tan2011dimensional,
ref/weyl1912asymptotische,
ref/xie2022discovery,
ref/xu2022ann,
ref/yan2026equalresponse,
ref/yuan2025information,
ref/zahm2020gradient,
ref/zhang2024clustering,
ref/zhang2025mutual
}

\end{document}